\documentclass[a4paper, 11pt, dvipsnames]{article}
\usepackage{jheppub} 

\usepackage{polyglossia}			
\setdefaultlanguage{english}		
\usepackage{fontspec}				
\usepackage{lmodern}

\usepackage{paralist}
\usepackage{parskip}

\usepackage{amsmath}				
\usepackage{amssymb}				
\usepackage{amsfonts}				
\usepackage{amsthm}					
\usepackage{xfrac}					
\usepackage{yhmath}					
\usepackage{braket}					
\usepackage{siunitx}
\usepackage{thmtools}
\usepackage{derivative}
\usepackage{dsfont}					
\usepackage{slashed}
\usepackage{mathtools}
\usepackage[f]{esvect}
\usepackage{listings}
\usepackage{algorithm}
\usepackage{algpseudocode}

\usepackage{float}					
\usepackage{graphicx}			
\usepackage{subcaption}			
\usepackage{wrapfig}	
\usepackage{hhline}				
\usepackage{multicol}
\usepackage{multirow}

\usepackage{tikz}
\usepackage[compat=1.1.0]{tikz-feynhand}

\declaretheoremstyle[spaceabove=6pt, spacebelow=6pt,
headfont=\normalfont\scshape\bfseries, notefont=\normalfont, 
notebraces={(}{)}, bodyfont=\slshape,
postheadspace=1em]{mystyle}

\declaretheorem[style=mystyle, title=Theorem]{theorem}
\declaretheorem[style=mystyle, title=Lemma, sibling=theorem]{lemma}

\newcommand{\e}{\mathrm{e}}
\renewcommand{\i}{\mathrm{i}}
\newcommand{\one}{\mathds{1}}

\newcommand{\B}{\mathcal{B}}
\newcommand{\R}{\mathbb{R}}
\newcommand{\C}{\mathbb{C}}
\newcommand{\N}{\mathbb{N}}
\newcommand{\Z}{\mathbb{Z}}

\newcommand{\fourier}{\mathcal{F}}
\newcommand{\schwartz}{\mathcal{S}}

\newcommand{\cring}[1]{\buildrel{\raisebox{-2pt}{\tiny$\circ$}}\over{#1}}
\newcommand{\sgn}{\operatorname{sign}}

\NewDifferential\pthdif{\mathcal{D}}
\NewDocumentCommand{\brldif}{om}{
	\IfNoValueTF{#1}{\frac{\odif{#2}}{2\pi}\,}{\frac{\odif[order=#1]{#2}}{(2\pi)^{#1}}\,}}	

\newcommand{\tr}{\operatorname{Tr}}
\newcommand{\arsinh}{\operatorname{arsinh}}
\newcommand{\artanh}{\operatorname{artanh}}
\newcommand{\lo}{\mathcal{O}}

\title{Coordinate-space representation of the hadronic vacuum polarization in lattice QCD: 
 a tree-level analysis of cut-off effects}

\author[a]{Georg~von~Hippel,}
\author[a,b,c]{Harvey~B.\ Meyer,}
\author[a]{Cornelia~T\"olle}

\affiliation[a]{PRISMA$^{++}$ Cluster of Excellence \& Institut f\"ur Kernphysik,\\
Johannes Gutenberg-Universit\"at Mainz,
D-55099 Mainz, Germany} 

\affiliation[b]{Helmholtz~Institut~Mainz,
Staudingerweg 18, D-55128 Mainz, Germany}

\affiliation[c]{
Theoretical Physics Department, CERN, 1211 Geneva 23, Switzerland
}

\emailAdd{hippel@uni-mainz.de}
\emailAdd{h.b.meyer@cern.ch}
\emailAdd{cotoelle@uni-mainz.de}

\preprint{CERN-TH-2026-315}

 \date{November 2026}

\abstract{Lattice QCD calculations of the hadronic vacuum polarization (HVP) represent an important ingredient for Standard Model predictions of the muon anomalous magnetic moment and the running of the electromagnetic coupling. An important source of systematic error is the continuum extrapolation, which in the case of the established time-momentum representation (TMR) method is known to suffer from logarithmically enhanced cut-off effects. In the present paper we analyze the continuum limit of the covariant coordinate space (CCS) method to leading order in lattice perturbation theory, where in contrast to TMR we find $O(a^2\ln(aQ))$ artifacts to be absent. For this analysis we derive explicit expressions for the continuum expansion of the Wilson propagator in position space using a more general framework that gives insights into the structure of position-space continuum expansions. We also present numerical results which can be used for tree-level improvement in full lattice QCD computations. Both analytical and numerical results reveal that space-time integrals can in principle be discretized without cut-off effects. 
These findings lead us to expect the continuum extrapolation of short-distance dominated HVP observables to be facilitated by the CCS representation.
}

\begin{document}

\maketitle

\section{Introduction}
\label{sec:Introduction}

The anomalous magnetic moment $a_\mu$ of the muon is one of the most intensively studied quantities in subatomic physics, with the long-term effort in refining the Standard Model prediction still ongoing~\cite{Aoyama:2020ynm,Aliberti:2025beg} and the experimental measurements having reached the spectacular precision of $1.45\times10^{-10}$, corresponding to 0.12\,ppm~\cite{Muong-2:2006rrc,Muong-2:2023cdq,Muong-2:2025xyk}. A crucial ingredient in making a true first-principles prediction for $a_\mu$ is the non-perturbative determination of the hadronic vacuum polarization (HVP) from lattice QCD, which also enters the calculation of other important high-precision observables such as the running of the electromagnetic coupling~\cite{Ce:2022eix,Conigli:2025qvh} and the electroweak mixing angle \cite{Erler:2024lds}. The most widely used method to compute the HVP from lattice QCD nowadays is based on the time-momentum representation (TMR)~\cite{Bernecker2011}, in which the HVP is written as a Euclidean time integral of the correlator of two vector currents projected to zero spatial momentum. An alternative is given by the covariant coordinate space (CCS) method~\cite{Meyer2017} in which the time integral is replaced by a spacetime integral, providing some additional flexibility in the evaluation.

Due to the high accuracy to which $a_\mu$ must be computed in order to be competitive with the experimental uncertainties, full control of all sources of systematic error is required. This includes the uncertainty arising from the extrapolation to the continuum limit, which must be well controlled, in particular in view of the possibility of logarithmically enhanced contributions \cite{Husung:2019ytz}.
Taking $M_\rho$ to be representative of the confinement scale, the absolute error incurred by neglecting the $a^2 m_\mu^2 \ln(a^2 M_\rho^2)$ effect in the continuum extrapolation of $a_\mu^{\rm hvp}$ with realistic lattice spacings was estimated to be a modest $0.4\times10^{-10}$ \cite{Ce:2021xgd}. Though small, such an effect becomes noticeable when lattice collaborations compute the “short-distance window” contribution, in which the relative size of the effect is enhanced. Similarly, in the case of the running of the electromagnetic coupling at high virtualities, the effect on the change in the vacuum polarization under a variation of the resolution scale by a factor of two, $\Pi(Q^2) - \Pi(Q^2/4)$, is enhanced to the order of $a^2Q^2 \ln(a^2Q^2)$.

To sketch the most direct line of argument leading to the prediction of these logarithmic $a^2$ effects, suppose we are computing $\Pi(Q^2) - \Pi(Q^2/4)$ at $Q^2\gg M_\rho^2$. To do so we perform a sum over all lattice points of the electromagnetic current correlator contracted with the tensors $\delta_{\mu\nu}$ and $x_\mu x_\nu$ and weighted by suitable functions of $|x|$. In the region of distances $|Q|^{-1}\gg |x|\gg a$, by dimensional analysis the leading cutoff effect on the radial integrand takes the form $a^2Q^2 d|x|/|x|$, which produces a logarithm. Its arguments come from the boundaries in the infrared, where the integral is cut off by $|Q|^{-1}$, and in the ultraviolet, where it is cut off by the lattice spacing $a$, thus producing the $\ln(a^2Q^2)$ enhancement.
A refined version of the argument is to use dimensional analysis to point out that the only scales available in the free massless theory are $a^2$ and $Q^2$, and therefore the infrared logarithm in $Q^2$, which is generated in a regime where the Symanzik expansion for on-shell correlation functions definitely holds~\cite{Sommer2023}, necessarily has the form $\ln(a^2Q^2)$.

However, for the CCS method we find that at large $|x|$, in particular at the infrared scale $|Q|^{-1}$, the $a^2Q^2 d|x|/|x|$ part of the integrand averages out upon performing the angular integration, and therefore no logarithm in $Q^2$ is generated. This is the key difference to the TMR method, which lacks the angular integral. That this cancellation is not spoiled by the fact that, in a non-perturbative lattice calculation, one performs a sum over the cubic lattice rather than an actual integral is shown in detail below.
How generic is this welcome cancellation of non-analytic lattice artifacts? We do not have a complete answer to this question at this point, however it is worth noting that the large-$(|x|/a)$ expansion of the free, massless scalar propagator on the cubic lattice enjoys the property that the lattice artifacts average to zero on the sphere \emph{to all orders in $a^2/x^2$}, as we discuss in the main body of this paper. As an immediate corollary, the asymptotic series of the correlation function $\langle \phi^n(x) \phi^n(0)\rangle$ with $n=2,3,\dots$, averaged analytically over the sphere of (large) radius $|x|$, has no $\lo(a^2)$ effects. Its leading discretization error $\lo(a^4)$ comes from the product of the $\lo(a^2)$ artifacts of two individual propagators and is, in essence, the property that we will exploit when analyzing the discretization errors on the vacuum polarization.
 Finally, we find both mathematical and empirical support for the possibility that spacetime integrals can be discretized without cut-off effects under reasonably general assumptions. In summary, our main results are
\begin{enumerate}
    \item \autoref{lemma:FourierTaylor}, which gives conditions under which the Taylor expansion in $a$ of a function commutes with the Fourier transform, and \autoref{eq:NoLatticeArtifacts}, which reveals the possibility of an artifact-free discretization of spacetime integrals,
    \item the absence of $a^2\ln(aQ)$ discretization artifacts at tree level for the CCS evaluation of the HVP due to a cancellation in the integration over the angular variables, 
    \item a strategy to optimize the continuum limit for the CCS method to potentially remove discretization artifacts and obtain a flatter continuum extrapolation.
\end{enumerate}

The paper is structured as follows. First, in \autoref{sec:ReviewCCSTMR} we give an overview of the main TMR and CCS formulas which are needed to compute the vacuum polarization. \autoref{sec:ExpansionWilsonPropagator} contains the formal framework which allows us to prove \autoref{lemma:FourierTaylor} and derive the continuum expansion of the Wilson propagator.  In \autoref{sec:CCSVacPol} we present the computational strategy and the numerical results for the CCS vacuum polarization, as well as an analytical description of the cut-off effects. We conclude the paper with a discussion of different improvement schemes for the continuum limit in \autoref{sec:ContLimitImprovement}. If not denoted otherwise  we use natural units, Einstein's summation convention and for $x\in\R^n$ and $k\in\N$ we define the notation
\begin{align*}
	x^k \coloneq \sum_i x_i^k~.
\end{align*}
We will use the following discretized derivatives and lattice momenta, 
\begin{align*}
    \partial_\mu^+ f(x) = \frac{f(x+a\hat{\mu}) - f(x)}{a} ~,\quad
	\partial_\mu^- f(x) = \frac{f(x) - f(x-a\hat{\mu})}{a} ~~~~\\
    \tilde{\partial}_\mu f(x) = \frac{\partial_\mu^+ + \partial_\mu^-}{2} f(x) ~,\quad \cring{p}_\mu = \frac{1}{a} \sin(ap_\mu) ~,\quad \hat{p}_\mu = \frac{2}{a}\sin\left(\frac{a}{2}p_\mu \right)~. 
\end{align*}

\section{Review of CCS and TMR}
\label{sec:ReviewCCSTMR}

This section serves to briefly summarize the TMR and CCS methods which are used to compute high-precision observables, in particular the hadronic vacuum polarization in lattice QCD \cite{Blum2023,Chao2023a}. We give an overview of the relevant formulas for computations of the vacuum polarization $\Pi(Q^2)$ and introduce the notation used in this work.

In both methods the main object of interest is the vector current correlator $G_{\mu\nu}(x) = -\tr\left[\gamma_\mu S(x) \gamma_\nu S(-x)\right]$, where $S(x)$ denotes the fermion propagator. It turns out useful to describe the correlator in terms of a few master integrals, to which we will refer as the master integral representation.  Consider the fermion propagator for a single color and flavor, which is given by 
\begin{align}
	S(x) = \int \brldif[4]{p} \e^{\i px}  \frac{-\i \gamma_\mu p_\mu  + m}{p^2 + m^2} = \left(-\gamma_\mu \partial_\mu + m\right)  \int \brldif[4]{p}   \frac{\e^{\i px}}{p^2 + m^2} ~.
\end{align}
Defining  $J_\mu  \coloneq   \partial_\mu J$ and $I \coloneq m J$ with the master integral
\begin{align}
	J(x) \coloneq \int \brldif[4]{p} \frac{\e^{\i px}}{p^2 + m^2}  = \frac{m}{4\pi^2 |x|} K_1(m|x|) \underset{m\rightarrow 0}{\longrightarrow}  \frac{1}{4\pi^2 |x|^2} ~,
\end{align}
 the propagator in position space can be written as $S(x) = - \gamma_\mu J_\mu(x)  + I(x) $ and the current correlator becomes
\begin{align}
    G_{\mu\nu} &= - 4 \delta_{\mu\nu}\left(I^2 +  J_\rho J_\rho \right) + 8 J_\mu J_\nu \underset{m\rightarrow 0}{\longrightarrow} \frac{1}{\pi^4 |x|^6} \left( -\delta_{\mu\nu} + 2 \frac{x_\mu x_\nu}{x^2} \right)~. \label{eq:cont_Gmunu}
\end{align}

The TMR method has been introduced in Ref.~\cite{Bernecker2011} and works in a mixed time-momentum representation. Here,  the vector current correlator is projected onto zero spatial momentum, which yields
\begin{align}
    G(t) = -\int\limits_{\R^3} \odif[order=3]{\vv{x}} G_{33} (t,\vv{x}) \underset{m\rightarrow0}{\longrightarrow} \frac{1}{6\pi^2 t^3}~.
\end{align}
The subtracted vacuum polarization can then be recovered by a one-dimensional integral
\begin{align}
	\hat{\Pi}(Q^2) \coloneq \Pi(Q^2) - \Pi(Q^2/4)  &= \int\limits_0^\infty \odif{t} \, \kappa(Q,t) G(t) 
	\label{eq:cont_TMRintegral}
\end{align}
with the integration kernel $\kappa(Q,t) = \frac{16}{Q^2} \sin^4\left(\frac{Qt}{4}\right)$. The $Q^2$-dependence of the vacuum polarization is therefore entirely encoded in the analytically known kernel function $\kappa(Q,t)$. For lattice computations the correlator $G(t)$ is replaced by a lattice correlator $G^L(t)$ and the infinite integral is replaced by a finite Riemann sum.

The CCS method, introduced in Ref. \cite{Meyer2017}, provides a Lorentz-covariant description in coordinate space  and leaves the direction of the momentum $Q$ open. Instead of a one-dimensional time integral we obtain the vacuum polarization via the four-dimensional space-time integral  
\begin{align}
	\hat{\Pi}(Q^2)  &= \int \odif[order=4]{x} \, h_{\mu\nu}(Q,x)G_{\mu\nu}(x) ~.\label{eq:cont_CCSintegral}
\end{align}
Again, the function $h_{\mu\nu}$ is analytically known and serves as an integration kernel which encodes the $Q^2$-dependence of $\hat{\Pi}$. One important difference to the TMR method is that this kernel function is only fixed up to a total derivative, so that we can exploit a certain flexibility of the kernel function in the lattice computations. In our calculations we will implement the transverse kernel $TV$ with $\partial_\mu h^{TV}_{\mu\nu} = 0$, the traceless kernel $TL$ with $\delta_{\mu\nu} h^{TL}_{\mu\nu} = 0$, and the $XX$-kernel specified by $h^{XX}_{\mu\nu} \propto x_\mu x_\nu$, which have already been implemented in previous analyses \cite{Ce2018,Chao2023a}. All these kernel functions are linear combinations of hypergeometric functions and are presented in more detail in \autoref{app:KernelFunctions}.

On a lattice with lattice spacing $a>0$ we estimate the vacuum polarization in CCS by 
\begin{align}
    \hat{\Pi}^L (Q^2) \coloneq a^4 \sum\limits_{\substack{x\in\Lambda_4\\ r_0 < |x| < R}} h_{\mu\nu}(Q,x)G^L_{\mu\nu}(x) ~,\label{eq:latt_CCSintegral}
\end{align}
where $G^L_{\mu\nu}$ is a discretization of the current correlator, and $r_0,R$ represent inner and outer radii at which the integration region is truncated, where typically $r_0\approx a$.

It is useful to also consider the radial form of \autoref{eq:cont_CCSintegral}, which is 
\begin{align}
    \hat{\Pi}(Q^2)  = 2\pi^2 \int\limits_{0}^\infty \odif{r}  r^3  \left( G_\delta (r) r^2 h_\delta(rQ) + G_{xx} (r) r^2 h_{xx}(rQ) \right)~.
	\label{eq:cont_SphericalCCSintegral}
\end{align}
Here we defined the contracted current correlators
\begin{align}
	G_\delta(|x|) &\coloneq \delta_{\mu\nu}G_{\mu\nu} (x) = -\frac{m^4}{\pi^4|x|^2}K_1^2(m|x|) - \frac{m^4}{2\pi^4|x|^2}K_2^2(m|x|)\underset{m\rightarrow0}{\longrightarrow} \frac{-2}{\pi^4 |x|^6} ~, \label{eq:cont_Gdelta} \\
	G_{xx}(|x|) &\coloneq  \frac{x_\mu x_\nu}{x^2}G_{\mu\nu}(x) = -\frac{m^4}{4\pi^4|x|^2}K_1^2(m|x|) + \frac{m^4}{4\pi^4|x|^2}K_2^2(m|x|) \underset{m\rightarrow0}{\longrightarrow} \frac{1}{\pi^4 |x|^6}  ~.
\end{align}
The definitions of $h_\delta$ and $h_{xx}$ then follow directly and are again presented in \autoref{app:KernelFunctions}. On the lattice this radial form of the spacetime integral translates to
\begin{align}
    \hat{\Pi}^L(Q^2) = a^4 \sum_{\substack{r^2\in a^2\N\\r_0<r<R}} \left( G^L_\delta (r) r^2 h_\delta(rQ) + G^L_{xx} (r) r^2 h_{xx}(rQ) \right) \nu(r) ~,
	\label{eq:latt_SphericalCCSintegral}
\end{align}
where $G^L_{\delta} (r), G^L_{xx} (r)$ denote spherical means of the contracted current correlators at radius $r$, and $\nu(r)$ is a weight function that counts how many lattice points are located at this radius. In \autoref{app:WeightsSphericalRiemann}, we describe how this weight function can be determined geometrically, while a number-theoretic derivation is provided  in Ref. ~\cite{Chao2023a}.

\section{Continuum expansion of the Wilson propagator}
\label{sec:ExpansionWilsonPropagator}

The evaluation of continuum expansions of lattice propagators in position space has been a recurring topic in lattice investigations. For example, the massless scalar propagator was investigated in \cite{Luescher1995}, while the massive case is treated in \cite{Paladini1999}. In both calculations, the asymptotic expansions of the investigated quantities in the limit $x\rightarrow\infty$ were evaluated. In this section we present a general formulation of Taylor expansions around $a\rightarrow0$ in the context of Fourier transforms. We use the framework of tempered distributions, which makes our approach very general and easy to apply to different physical quantities. Additionally, a detailed description of the mathematical foundations provides further structural insights such as the possibility to evaluate spacetime integrals on the lattice with no artifacts. Our notation is based on Vladimirov \cite[chapter 2]{Vladimorov1971}, who also provides a brief and yet sufficiently complete introduction into the required basics of distribution theory.  

\subsection{Mathematical framework}
\label{sec:MathFrame}

Recall that on an infinite lattice $\Lambda_a^n \coloneq a\Z^n$ the Fourier transform that transfers position space observables $f_a: \Lambda_a^n \rightarrow \C$ to momentum space $\tilde{f}_a: \B_a^n \rightarrow \C$, with $\B_a^n \coloneq \left[-\frac{\pi}{a},\frac{\pi}{a}\right)^n$ is 
\begin{align}
	f_a(x) \coloneq \int\limits_{\B_a^n} \brldif[n]{p} \e^{\i px} \tilde{f}_a(p)  ~ ,\quad \tilde{f}_a(p) \coloneq a^n \sum_{x\in\Lambda_a^n} \e^{-\i px} f_a(x)~. \label{eq:DefLattFourier}
\end{align}
Given that $\tilde{f}_a(p) \in \mathcal{S}(\B_a^n)'$ is the kernel of a regular distribution on the $n$-dimensional torus or Brillouin zone $\B_a^n$, $f_a(x)$ is well defined and its Fourier series converges weakly, i.e. in the distributional sense. On the other hand, if for large $x$ one has $|f_a(x)| = \lo(|x|^N)$ for an $N\in\N$, then the Fourier series $\tilde{f}_a(p)$ is convergent. The usual $\delta$-identities read
\begin{align}
	\delta_{xy} = a^n  \int\limits_{\B_a^n} \brldif[n]{p} \e^{\i p(x-y)} ~,\quad 
	(2\pi)^n \sum_{\nu\in\Z^n} \delta^n\left(p+\frac{2\pi\nu}{a}\right) = a^n \sum_{x\in \Lambda_a^n} \e^{-\i p x} 
\end{align}
and can be used to further check the well-definedness of \autoref{eq:DefLattFourier}.

The attempt to analyze the limit $a\rightarrow0$ directly, quickly turns out to be unhandy, as by the above definitions this involves not only a sequence of functions $f_a,\tilde{f}_a$ but also of the underlying spaces $\Lambda_a^n, \B_a^n$. Even the notion of a pointwise limit $f_a(x) \rightarrow f(x)$ is potentially problematic, as $f_a(x)$ is not defined for an $x \in\R^n\setminus\Lambda_a^n$. We therefore interpret $\tilde{f}_a(p)$ as a tempered distribution $\tilde{f}_a(p)\one_{\B_a^n}(p) \in \schwartz(\R^n)'$ by setting it to zero outside of the Brillouin zone. The Fourier transform $\fourier: \schwartz(\R^n)' \rightarrow \schwartz(\R^n)'$  thus defines a consistent extension of the domain of $f_a(x)$ to the full $\R^n$ by
\begin{align}
	f_a(x) = \int\limits_{\R^n} \brldif[n]{p} \e^{\i px} \tilde{f}_a(p)\one_{\B_a^n}(p) \quad \in \quad \schwartz(\R^n)' ~.
\end{align}

These definitions already allow us to obtain the following result, which ensures that the limit $a\rightarrow 0$ is generally well-defined.
\begin{lemma}
	Let $\tilde{f}_a\in \mathcal{S}(\B_a^n)'$ for all $a>0$ and $\tilde{f}\in\mathcal{S}(\R^n)'$ be such that $\tilde{f}_a \one_{\B_a^n} \rightarrow \tilde{f}$ weakly for $a\rightarrow0$.
	Then the limit of Fourier transforms exists and is given by
	\begin{align}
		\lim\limits_{a\rightarrow0} f_a = \lim\limits_{a\rightarrow0} \fourier\left( \tilde{f}_a \one_{\B_a^n}\right)  = \fourier\left( \tilde{f} \right)  = f~. 
	\end{align}
\end{lemma} 
\begin{proof}
    This follows from the continuity of the Fourier transform with respect to weak convergence.
\end{proof}

For convenience we firstly restrict our analysis to momentum space functions $\tilde{f}_a(p)\in \mathcal{C}^\infty (\R^n \times \R^+)$ that are smooth in both parameters $p$ and $a$, so that the Taylor expansion is well-defined everywhere. This usually holds for massive propagators. As the following lemma shows, in that case the Fourier transform and Taylor expansion ``commute". The main idea of the proof is that for rapidly decreasing functions any boundary terms vanish as $a\rightarrow 0$ so that the order of Fourier transform and derivative in $a$ can be switched. A slight generalization of this Lemma towards $\tilde{f}_a(p)$ which need not be smooth in $p$ is discussed below. 

\begin{lemma}
	\label{lemma:FourierTaylor}
	Let $\tilde{f}_a(p) \in \mathcal{C}^\infty (\R^n \times \R^+)$  and $\tilde{f}^k \in \mathcal{S}(\R^n)'$  such that for all $k\leq K\in\N_0$ it is $\left(\odv[order=k]{}{a} \tilde{f}_a\right) \one_{\B_a^n} \rightarrow \tilde{f}^{(k)}$ weakly for $a\rightarrow0$. If moreover for all $k\leq K$ there are $C,M >0$ and $N\in\N$  such that for all $a$
	\begin{align}
		\left(\odv[order=k]{}{a} \tilde{f}_a\right) \one_{\B_a^n}(p),\tilde{f}^{(k)}(p) \leq M |p|^N \qquad \text{for all} \quad |p| > C 
		\label{eq:AssumptionFourierTaylor}
	\end{align}	
	then the following weak limit of Fourier transforms exists and is given by
	\begin{align}
		f^{(K)} = \lim\limits_{a\rightarrow0} \odv[order=K]{}{a} f_a =	\lim\limits_{a\rightarrow0} \odv[order=K]{}{a} \fourier\left( \tilde{f}_a \one_{B_a^n}\right)  = \fourier\left( \tilde{f}^{(K)} \right)  ~.
	\end{align}
\end{lemma}
\begin{proof}
	First, we note that $f_a(x)$ is also smooth in both parameters, as
	\begin{align}
		f_a(x) = \int\limits_{\B_a^n} \brldif[n]{p} \e^{\i px} \tilde{f}_a(p) \in \mathcal{C}^\infty(\R^n\times \R^+)
        \label{eq:LemmaFourierTaylor_SmoothPositionSpace}
	\end{align}
	so that we can take all derivatives $ \odv[order=k]{}{a} f_a(x)
	$. Now we show that these derivatives converge towards a tempered distribution  $f^{(k)}$ as stated above. Therefore, let $\varphi\in\schwartz(\R^n)$. Then 
	\begin{align}
		\lim\limits_{a\rightarrow0} \left( \odv[order=K]{}{a} f_a * \varphi \right) (x) = \lim\limits_{a\rightarrow0} \odv[order=K]{}{a} \int\limits_{\B^n} \brldif[n]{p} \e^{\i px}\tilde{f}_a (p)  \tilde{\varphi}(p)~.\label{eq:LemmaFourierTaylor_LeibnizRule}
	\end{align} 
	The derivative can be evaluated by the Leibniz rule, where the boundary terms of the Brillouin zone vanish for $a\rightarrow0$, as by the assumption from \autoref{eq:AssumptionFourierTaylor} the integrands are dominated by a rapidly decreasing function. By weak convergence we eventually get
	\begin{align}
		\lim\limits_{a\rightarrow0} \left( \odv[order=K]{}{a} f_a * \varphi \right) (x) = \int\limits_{\R^n} \brldif[n]{p} \e^{\i px} \tilde{f}^{(K)} (p) \tilde{\varphi}(p)  =   \left( f^{(k)} * \varphi \right) (x)~.
	\end{align}
	As this holds for all $\varphi\in\mathcal{S}(\R^n)$ we found the distributional limit $f^{(K)} = \fourier\left( \tilde{f}^{(K)} \right)$.  
\end{proof}

We want to discuss now what happens if $\tilde{f}_a(p)$ is not smooth, as is usually the case for massless propagators. Assume that $\tilde{f}_a(p)\in\mathcal{C}^\infty(\R^n\setminus N \times \R^+)$ where $N$ is a set of finitely many points in $\R^n$ with $N\cap\partial\B_a^n =\emptyset$. It is clear that a Taylor expansion is then not defined for $p\in N$, but this is not a problem as we can simply avoid these points in momentum space, and when considering position space, $N$ is a null set that does not affect the Fourier integrals. As $\tilde{f}_a(p)$ is still the kernel of a tempered distribution, the conclusion of \autoref{eq:LemmaFourierTaylor_SmoothPositionSpace} remains correct 
and also the boundary terms in \autoref{eq:LemmaFourierTaylor_LeibnizRule} are well-behaved because we did not permit divergences at $\partial\B_a^n$. 

An interesting consequence of the above considerations is that for the so constructed $f_a:\R^n\rightarrow\C$, the Riemann sum represents an exact evaluation of the Fourier integral for each momentum $p$ in the Brillouin zone with finite $\tilde{f}_a(p)$, 
\begin{align}
	 a^n \sum_{x\in\Lambda_a^n} \e^{-\i px} f_a(x) = \tilde{f}_a(p) = \int\limits_{\R^n} \odif[order=n]{x} \e^{-\i px} f_a(x) ~.
     \label{eq:NoSummationArtifacts}
\end{align}
In particular, from this observation we can infer the absence of lattice artifacts from integration over position space in special cases: Consider, for example, a theory without explicit energy scales, such as masses etc. In this case, all lattice artifacts in momentum space must appear in a product $(ap)$ with the momentum, so that $\tilde{f}_a(p=0) = \tilde{f}(p=0)$ must be artifact free. This leads to the formal relation
\begin{align}
    a^n \sum_{x\in\Lambda_a^n} f_a(x) =  \int\limits_{\R^n} \odif[order=n]{x} f_a(x)  = \tilde{f}_a(0) = \tilde{f}(0) = \int\limits_{\R^n} \odif[order=n]{x}  f(x) ~,
    \label{eq:NoLatticeArtifacts}
\end{align}
provided that all expressions exist. Other important examples where this relation is valid are the massive scalar propagator $(\hat{p}^2 + m^2)^{-1}$ as well as the unimproved Wilson propagator $\sim \left( \cring{p}^2 + \left(\frac{a}{2} \hat{p}^2 + m\right)^2 \right)^{-1}$, which at zero momentum are the same on the lattice and in the continuum. A more detailed analysis of these cases is conducted in the next section.

\subsection{Application to the scalar propagator}
\label{sec:ScalarPropagator}

In the following we want to apply \autoref{lemma:FourierTaylor} to the well-known results for the asymptotic expansion of the scalar propagator $\tilde{s}_a(p,m) \coloneq (\hat{p}^2 +m^2)^{-1}$ \cite{Luescher1995,Paladini1999}. In these references the expansions have been determined  for $x\rightarrow\infty$ in lattice units instead of taking $a\rightarrow0$. This way, the problem of the sequence of spaces is solved by relating them to the ``unit spaces'' $\B_1^n = [-\pi,\pi]^n$, $\Lambda_1^n = \Z^n$ with $a\equiv 1$, instead of embedding them into the continuum $\R^n$. From a physics perspective, these two approaches correspond to the way the lattice is seen in quantum field theory, where it serves as a regulator and the limit $a\to0$ is to be taken at the end, versus how it is seen in statistical mechanics, where e.g. in a spin model the lattice spacing is a constant set by some underlying background physics and is most naturally set to unity; the continuum limit of quantum field theory then corresponds to a diverging correlation length in statistical physics.

Before applying  \autoref{lemma:FourierTaylor}  we need to check that the assumptions are fulfilled. For this purpose note that in the Brillouin zone $\frac{1}{\hat{p}^2} \leq \frac{\pi^2}{4p^2}$, which allows us to dominate $\tilde{s}_a(p,m)$ by a tempered distribution $\propto p^{-2}$. An analogue argumentation also holds for the derivatives $\tilde{s}^{(k)}_a(p,m)$ which scale like $p^{-2}$ multiplied by some polynomial expression. Lastly, we note that the only pole is located at $p=0,m=0 \notin \partial \B_4$ so that  we can use the results from \autoref{lemma:FourierTaylor}.  As in \cite{Paladini1999}, we perform the computation for $m>0$ and take the limit $m\rightarrow 0$ at the end. We justify this by 
\begin{align}
    s^{(k)} (x,0) = \fourier\left[\tilde{s}^{(k)}(p,0) \right] = \fourier\left[\lim_{m\rightarrow 0 } \tilde{s}^{(k)}(p,m)  \right] = \lim_{m\rightarrow 0 } s^{(k)} (x,m)~.
\end{align}
Again, we used dominated convergence to pull out the massless limit, and furthermore exploited that by the analytic form of $\tilde{s}_a(m,p)$ we can switch the limits in $a$ and $m$. 

The expansion of $\tilde{s}_a(p,m)$ around zero lattice spacing is given by 
\begin{align}
    \tilde{s}_a(p) = \frac{1}{p^2+m^2} +  \frac{a^2}{12}\frac{p^4}{(p^2+m^2)^2} + \frac{a^4}{144}\frac{(p^4)^2}{(p^2+m^2)^3} - \frac{a^4}{360}\frac{p^6}{(p^2+m^2)^2} + \lo(a^6) ~.
\end{align}
Therefore we obtain the second-order coefficient in the position space expansion as
\begin{align}
    s^{(2)}(x,m) &=   
    \frac{1}{12} \sum_{\mu} \partial_\mu^4 \int \brldif[4]{p}  \frac{\e^{\i px }}{(p^2+m^2)^2}= \frac{1}{12\cdot 8\pi^2 } \sum_{\mu}\partial_\mu^4 K_0(m|x|) \notag \\
     &= \frac{1}{8\pi^2} \frac{m^2}{|x|^2}K_2(m|x|) - \frac{1}{16\pi^2}\frac{m^3}{|x|} K_3(m|x|) + \frac{1}{96\pi^2} \frac{m^4 x^4}{|x|^4} K_4(m|x|)~.
\end{align}
Here, $K_n$ denotes the modified Bessel function of the second kind, and the integration and several derivatives have been evaluated with the help of the identities in \autoref{app:BesselIdentities}. We note that this result
 is precisely what has been obtained in \cite{Paladini1999} and for $m\rightarrow 0 $ this yields $s^{(2)}(x,0) = \frac{1}{4\pi^2 |x|^4}(-1 + 2\hat{x}^4)$ as in \cite{Luescher1995}, where we have defined $\hat{x} \coloneq  \frac{x}{|x|}$. At this point we also want to relate the second-order correction to the observation from \autoref{eq:NoLatticeArtifacts}. The polynomial $-1 + 2\hat{x}^4$ vanishes when integrated over the unit sphere and thus shows the equality of the integral over $s(x,0)$ and $s_a(x,0)$ up to second order. 

The fourth-order terms follow analogously by 
\begin{align}
    s^{(4)}(p,m) &=   
     \frac{1}{144} \left(\sum_{\mu} \partial_\mu^4\right)^2  \int \brldif[4]{p}  \frac{\e^{\i px }}{(p^2+m^2)^3} + \frac{1}{360} \sum_{\mu} \partial_\mu^6  \int \brldif[4]{p}  \frac{\e^{\i px }}{(p^2+m^2)^2} \notag\\     
     &= \frac{1}{144} \left(\sum_{\mu} \partial_\mu^4\right)^2  \frac{1}{32\pi^2} \frac{|x|}{m}K_{-1}(m|x|) + \frac{1}{360} \sum_{\mu} \partial_\mu^6  \frac{1}{8\pi^2 }  K_0(m|x|) 
\end{align}
As the evaluation of the derivatives gets increasingly tedious, it will be omitted at this point. The limit $m\rightarrow 0 $ yields $s^{(4)}(p,0) = \frac{1}{4\pi^2 |x|^6} \left(-4+16\hat{x}^4 - 48\hat{x}^6 + 40 \left(\hat{x}^4 \right)^2\right) $. Again, this agrees with \cite{Luescher1995} and also vanishes when integrated over a sphere, which extends the above observation to the fourth order.

In fact, this property that the cut-off effects vanish by angular integration extends to all orders in $a^2$, as we want to discuss now. We use that the Taylor-expansion of the propagator can be written as
\begin{align}
    \tilde{s}_a(p,0) = \frac{1}{p^2} \sum_{k=0}^\infty a^{2k}g_{2k}(p) \label{eq:taylora2k}
\end{align}
where, by dimensional reasoning, $g_{2k}(p)$ is homogeneous of degree $2k$, that is $g_{2k}(\lambda p) = \lambda^{2k}g_{2k} (p)$ for all $\lambda\in\R$. We want to use this to investigate the spherically averaged $2k$-th Taylor coefficient in position space. By \autoref{lemma:FourierTaylor} this is precisely
\begin{align}
    \int\limits_{SO(4)}\odif{R} \int\limits_{\R^4} \brldif[4]{p} \, e^{ip\cdot Rx} g_{2k}(p)
\end{align}
where $\odif{R}$ is the Haar measure on $SO(4)$. Next, we commute the angular averaging with the Fourier transform which lets us write
\begin{align}
     \int\limits_{\R^4} \brldif[4]{p} \, e^{ip\cdot x} \left(  \int\limits_{SO(4)}\odif{R}\, g_{2k}(Rp) \right) = \int\limits_{\R^4} \brldif[4]{p} \, e^{ip\cdot x} \bar{g}_{2k}(|p|) 
\end{align}
where $\bar{g}_{2k}(|p|)$ is still homogeneous of degree $2k$. As it only depends on one variable $|p|$ it has to equal $\bar{g}_{2k}(|p|) = c |p|^{2k}$
for some constant $c$. This implies that for the entire expression we obtain
\begin{align}
    \int\limits_{SO(4)}\odif{R} \int\limits_{\R^4} \brldif[4]{p} \, e^{ip\cdot Rx} g_{2k}(p) = \int\limits_{\R^4} \brldif[4]{p} \, e^{ip\cdot x} \frac{c}{p^2} (p^2)^k \overset{x\neq 0 , k>0}{=} 0~. \label{eq:angularavgzero}
\end{align}
The final equality follows as the Fourier transform of a polynomial is some combination of (derivatives of) the $\delta$-distribution which only contributes at $x=0$ where we anyway expect the asymptotic expansion to break down. This argument extends to any spacetime dimension $d\geq 2$ and to other local discretizations of the action $S = \frac{1}{2}\int d^dx \,(\partial_\mu\phi)^2$ on the cubic lattice.

\subsection{Application to the Wilson propagator}

To translate the master integral representation from \autoref{sec:ReviewCCSTMR} to the lattice, we consider the $\lo(a)$-improved Wilson propagator,
\begin{align}
	\tilde{S}^L(p) = \frac{-\i \gamma_\mu \cring{p}_\mu + \frac{a}{2} \hat{p}^2 + m}{\cring{p}^2 + \left(\frac{a}{2} \hat{p}^2 + m\right)^2} (1+am) ~.
\end{align}
with $m = m_P \left(1 + \frac{a}{2}m_P\right)$, where $m_P$ denotes the physical mass.
Defining  $J^L_\mu  \coloneq   \tilde{\partial}_\mu J^L$ and $I^L \coloneq   \left(-\frac{a}{2}\Delta^L + m\right) J^L$ with 
\begin{align}
	J^L(x) =  \int\limits_{\B^4} \brldif[4]{p}\e^{\i px} \frac{1+am}{\cring{p}^2 + \left(\frac{a}{2}\hat{p}^2 + m\right)^2} 
	\label{eq:MasterJ}
\end{align}
 the Wilson propagator in position space can be written as 
\begin{align}
	S^L(x) &= \left( -\sum_\mu \gamma_\mu J^L_\mu(x)  + I^L(x) \right) ~. 
	\label{eq:WilsonMasterintegrals}
\end{align}
This allows us to deduce the continuum expansion for the Wilson propagator from the expansion of the integral $J^L(x)$.  The latter can be obtained from  $\tilde{J}^L(p)$ with an analogue argumentation as in \autoref{sec:ScalarPropagator}. In particular, we highlight that  for $m=0$ the Taylor coefficients again vanish by angular integration.

Explicit expressions for the expansion to second order are given in the following. Evaluating the Taylor series in momentum space is straightforward and yields 
\begin{align}
	\tilde{J}^L(p) = \frac{1}{m_P^2 + p^2} + \frac{a^2}{12} \frac{3m_P^4 + p^4 - 6 \sum\limits_{\mu<\nu} p_\mu^2 p_\nu^2}{(m_P^2 + p^2)^2} +  \mathcal{O}(a^3)~. \label{eq:TaylorJtildeMassive}
\end{align}
In position space one obtains $J^L(x) = J(x) + a^2j^{(2)}(x)  + \mathcal{O}(a^3)$ where
\begin{align}
	J(x) &= \frac{m_P}{4\pi^2 |x|}K_1 \label{eq:Expansion_j(0)} \underset{m_P\rightarrow0}{\longrightarrow} \frac{1}{4\pi^2 |x|^2} \\
	j^{(2)}(x) &=\frac{1}{(4\pi)^2} \left[ \frac{2}{3}m_P^4\hat{x}^4 K_2 +   \left( - 1 + 2 \hat{x}^4 \right) \left( 2 \frac{m_P^3}{|x|} K_1  + 8 \frac{m_P^2}{|x|^2} K_2\right)  \right]  \notag \\ 
    &\underset{m_P\rightarrow0}{\longrightarrow} \frac{1}{\pi^2 |x|^4} \left( - 1 + 2 \hat{x}^4 \right)  ~. \label{eq:Expansion_j(2)}
\end{align}
Here we have introduced the shorthand notation $K_\rho \coloneq K_\rho(m_P|x|)$.

The expansion of the Wilson propagator can be deduced from the master integral representation   $S^L(x) = \left( -\sum_\mu \gamma_\mu J^L_\mu(x)  + I^L(x) \right)$  in  \autoref{eq:WilsonMasterintegrals}. We use that
\begin{align}
	\tilde{\partial}_\mu = \partial_\mu + \frac{1}{6}a^2\partial_\mu^3 + \mathcal{O}(a^3) \qquad \text{and} \qquad
	\frac{a}{2}\Delta^L = 	\frac{a}{2} \Delta + \mathcal{O}(a^3)
\end{align}
which can be seen by letting the derivatives act on test functions or by applying \autoref{lemma:FourierTaylor} to  $\cring{p}_\mu$ and $\hat{p}^2$, respectively. For $I^L(x) = \left(-\frac{a}{2}\Delta^L + \left(m_P+\frac{a}{2}m_P^2\right)\right) J^L(x)$ we also exploit that $J(x)$  fulfills the Klein-Gordon equation $(\Delta - m_P^2)J(x)=0$ for $x\neq0$. We get
\begin{align}
	J^L_\mu(x) &= J_\mu(x) + a^2 \left(\partial_\mu j^{(2)}(x) + \frac{1}{6}\partial_\mu^3 J (x)\right) + \mathcal{O}(a^3)\label{eq:TaylorJmu} \\
	I^L(x) &= I(x) + a^2 m_P j^{(2)}(x) + \mathcal{O}(a^3) \label{eq:TaylorI} ~.
\end{align}
Explicitly, the respective second-order terms read
\begin{align}
	j_\mu^{(2)}(x)
	&= \frac{1}{(4\pi)^2}\left[ -2\frac{m_P^4 x^4 x_\mu}{|x|^6}K_2 -\frac{2}{3}\frac{m_P^5 x^4 x_\mu}{|x|^5}K_1 + \frac{(|x|^2x_\mu - 2x_\mu^3)}{|x|^5} \left( 
	2m_P^3K_1 + 8\frac{m_P^2}{|x|}K_2 
	\right)  \right. \notag\\
	&\quad + \frac{(|x|^2x_\mu^3 - x^4x_\mu)}{|x|^6}\left( 2 m_P^4 K_2  + 16 \frac{m_P^3}{|x|} K_1 + 64 \frac{m_P^2}{|x|^2} K_2 \right) \notag \\
	&\quad \left. +  (1-2\hat{x}^4)\left(2\frac{m_P^4x_\mu}{|x|^2}K_2  + 8 \frac{m_P^3x_\mu}{|x|^3}K_1 + 32\frac{m_P^2x_\mu}{|x|^4}K_2 \right) \right] \notag \\
	& \underset{m_P\rightarrow 0}{\longrightarrow} ~~ \frac{(|x|^2x_\mu - 2x_\mu^3)}{|x|^8 \pi^2} + 8\frac{(|x|^2x_\mu^3 - x^4x_\mu)}{|x|^{10} \pi^2}  +  (1-2\hat{x}^4)\frac{4x_\mu}{|x|^6\pi^2}  \label{eq:Expansion_jmu(2)}\\
	i^{(2)}(x) &= \frac{1}{(4\pi)^2} \left[ \frac{2}{3}m_P^5\hat{x}^4 K_2  +   \left( - 1 + 2 \hat{x}^4 \right) \left( 2 \frac{m_P^4}{|x|} K_1 + 8 \frac{m_P^3}{|x|^2} K_2 \right)  \right]  ~~\underset{m_P\rightarrow 0}{\longrightarrow}~~ 0~.  \label{eq:Expansion_i(2)}
\end{align}
For the further usage of these formulas, note that they simplify significantly when contracted with $x_\mu$. In particular, any  contribution to the scalar expressions $i^{(2)}$ and $x_\mu j^{(2)}_\mu$ either vanishes for $m_P \rightarrow 0$ or is proportional to $ (1-2\hat{x}^4)$ and hence vanishes after angular integration, as $\int \odif{\Omega_x} (1-2\hat{x}^4) = 0 $.

\section{The CCS vacuum polarization}
\label{sec:CCSVacPol}

We evaluate the subtracted vacuum polarization for free fermions with vanishing mass and at charm mass $m_P = \SI{1.27}{GeV}$ for  virtualities $\SI{2}{GeV}\leq Q \leq \SI{8}{GeV}$ and lattice spacings $a\in\{\SI{0.03}{fm},\SI{0.04}{fm}, ... ,\SI{0.1}{fm}\}$, which cover the range of the currently available CLS ensembles \cite{Strassberger2021}. The code is provided as ancillary material and can be extended to further parameters if desired. Also, the computed data for $G^L_\delta$ and $G^L_{xx}$ is given for both masses.

\subsection{Computational strategy on the lattice}
\label{sec:ComputationalStrategy}

As described in the introduction, we use the local-local vector current correlator $G^L_{\mu\nu}$,  built from the Wilson propagator $S^L$.  The master integral representation lets us write 
\begin{align}
	G^L_{\mu\nu} (x)  = - 4 \delta_{\mu\nu}\left(\left(I^L\right)^2(x) + \sum_\rho \left(J_\rho^L\right)^2(x)\right) + 8 J^L_\mu(x)J^L_\nu(x)~.
	\label{eq:latt_Gmunu}
\end{align}
It therefore suffices to explicitly compute the master integral $J^L$ and from that deduce $I^L$, $J_\mu^L$ and eventually $G^L_{\mu\nu}$. To evaluate $J^L$ we compute one dimension of the integral analytically, and the remaining three dimensions numerically. For the details of this procedure see \autoref{app:ComputationalDetails}.

After having computed the values for $G^L_{\mu\nu}$ they are stored to be reused for the evaluation of the vacuum polarization. To reduce memory requirements, we use the radial form of the Riemann sum from \autoref{eq:latt_SphericalCCSintegral} 
\begin{align}
	\hat{\Pi}^L(Q^2) = a^4 \sum_{\substack{r^2\in a^2\N\\0<r<R}} \left( G^L_\delta (r) r^2 h_\delta(rQ) + G^L_{xx} (r) r^2 h_{xx}(rQ) \right) \nu(r)~.
	\label{eq:latt_SphericalRiemannianSum_inclrR}
\end{align}
where $\nu(r)$ counts how many lattice points are located at this radius, see \autoref{app:WeightsSphericalRiemann}, and the sum is truncated at an inner radius $r_0\approx a$ and at an outer radius $R$. While the outer truncation simply serves to make the sum finite, removing the summand at the origin avoids the $r^{-2}$ divergence of the Cartesian continuum integrand $h_{\mu\nu}G_{\mu\nu}$ and also facilitates the cut-off effect analysis, which treats lattice artifacts as perturbations in $a/r$, i.e. assuming $r\gtrsim a$. The spherical means of the contractions
\begin{align}
	G^L_{\delta}(r) \coloneq \langle \delta_{\mu\nu} G^L_{\mu\nu}(x)\rangle_{|x|=r} \qquad\text{and}\qquad G^L_{xx}(r) \coloneq \left\langle \frac{x_\mu x_\nu}{x^2} G^L_{\mu\nu}(x) \right\rangle_{|x|=r} ~. \label{eq:SphericalMeansGmunu}
\end{align}
 can be stored with relatively low memory requirements for different values of $m_P$ and $a$ and finally be plugged into \autoref{eq:latt_SphericalRiemannianSum_inclrR}. This structure allows one to efficiently compute $\hat{\Pi}^L (Q^2)$  for different choices of the kernel, given that the hypergeometric functions can be evaluated efficiently, which is the case for many established programming languages.

To control the systematic error introduced by the outer cut-off at $R$ we use the following procedure in the massless case.

First, we truncate the sum at $R=\SI{1.75}{fm}$, as the computational cost for evaluating the master integral $J^L$ becomes unreasonable at larger radii. To extend the sum on $\SI{1.75}{fm}<R<R_{\rm{cut}}\leq\SI{5}{fm}$ we use the analytical results from the preceding section to approximate the lattice current correlator up to $\lo(a^4)$ as $G^L_{\mu\nu}(x) \approx G_{\mu\nu}(x) + a^2 g_{\mu\nu}^{(2)}(x)$.

To estimate the error $\Delta_R$ introduced by the cut at $R$, we use the asymptotic continuum behavior of the integrand. This yields
\begin{align}
    \Delta_R^{TV} = \frac{1}{\pi^2(RQ)^2} ~,\quad \Delta_R^{TL} = \frac{8(\sqrt{8} + 32)}{7\pi^2\sqrt{\pi} (RQ)^{7/2}}~,\quad \Delta_R^{XX} = \frac{4(\sqrt{8} + 16)}{15\pi^2\sqrt{\pi} (RQ)^{5/2}}
\end{align}
where for $\Delta_R^{TL}$  and $\Delta_R^{XX}$ oscillating prefactors in the asymptotics have been omitted.

\begin{figure}[H]
    \centering
    \begin{subfigure}{0.49\textwidth}
    \includegraphics[width=\linewidth]{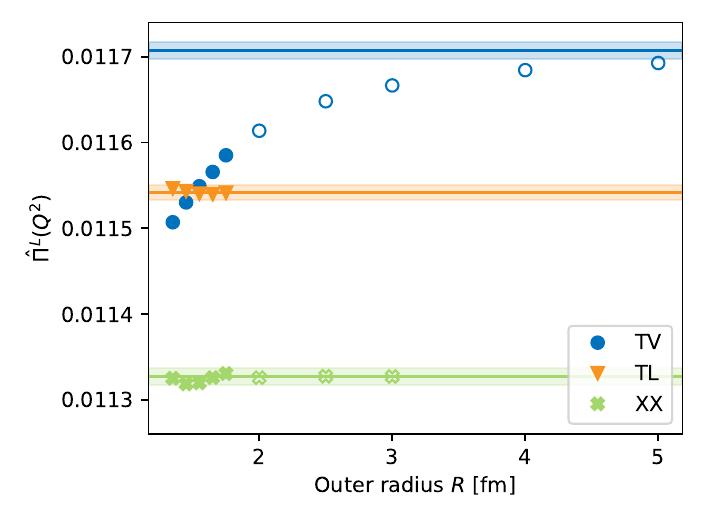}
    \end{subfigure}
    \begin{subfigure}{0.49\textwidth}
    \includegraphics[width=\linewidth]{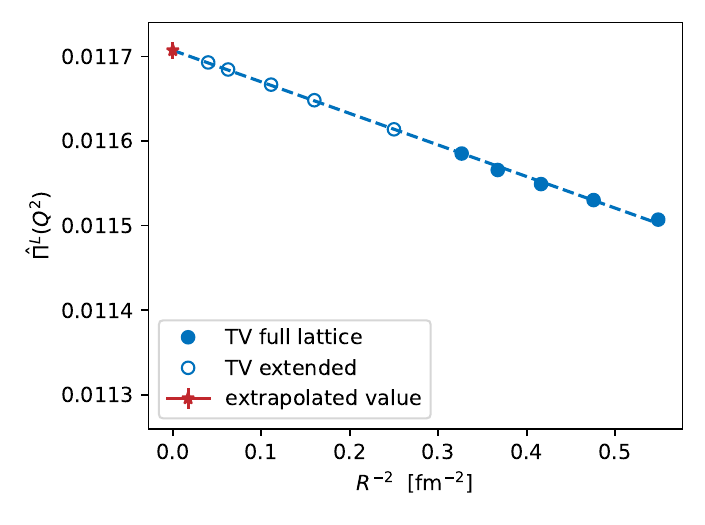}
    \end{subfigure}
    \caption{Results for the vacuum polarization $\hat{\Pi}^L(Q^2)$ at the finest considered lattice spacing of $a=\SI{0.03}{fm}$, $m_P=0$ and $Q=\SI{4}{GeV}$. The left plot depicts the convergence of the $TV$, $TL$ and $XX$ kernels for different integration radii $R$. The bands represent the values and systematic errors that are considered in the remaining analysis. The right plot illustrates how the result for the $TV$ kernel $R\rightarrow\infty$ is extrapolated from a linear fit in $R^{-2}$. In both figures filled symbols mark the full lattice calculation and open symbols the extension with analytical $\lo(a^4)$-approximation of $G_{\mu\nu}^L(x)$. }
    \label{fig:ConvergenceCCS}
\end{figure}

In all cases we choose $R_{\rm{cut}}$ such that $\Delta_{R_{\rm{cut}}}<10^{-5}$ or at most $R_{\rm{cut}}=\SI{5}{fm}$. Keeping $R_{\rm{cut}}$ at moderate sizes avoids numerical issues in the evaluation of the integrand itself. For $TL$ and $XX$ this procedure yields a rather conservative error estimate as the just mentioned oscillations in the integrand speed up the convergence. For $TV$ we use $\Delta_R^{TV}\sim R^{-2}$ to perform an extrapolation towards $R\rightarrow\infty$ as our best guess for the final result, see \autoref{fig:ConvergenceCCS}. In combination with this extrapolation we also assume the error estimate of $\Delta_R^{TV}$ to be conservative. 

In the case of non-vanishing fermion masses, the convergence is improved significantly, because all integrands are exponentially damped. We choose $R=\SI{0.75}{fm}$ for all kernels and assume no error from this truncation.

\subsection{Determination of continuum value}
To interpret the obtained lattice data, we want to exploit that in our case the vacuum polarization can be explicitly calculated. Therefore, we compute the continuum vacuum polarization as follows.  We start with the formula
\begin{align}
	\Pi(Q^2)- \Pi(0)
	= \frac{1}{2\pi^2} \int\limits_0^1 \odif{x} \, x(1-x) \ln  \left[\frac{Q^2}{{m^2}} x(1-x) + 1\right]  \label{eq:cont_SchwartzVP}
\end{align}
whose derivation in Minkowski metric can be found in standard text books on QFT such as \cite{Schwartz2021}. Integration by parts then yields
\begin{align}
	\Pi(Q^2)- \Pi(0) = -\frac{1}{12\pi^2} \int\limits_0^1 \odif{x} \,  \frac{3x^2-2x^3 - 6x^3 +4x^4}{ -x^2 + x + \frac{m^2}{Q^2}}
\end{align}
from which one finds \cite{Gradshteyn:TISP:book}
\begin{align}
	\Pi(Q^2)- \Pi(0) =  -\frac{5}{36\pi^2} + \frac{1}{3\pi^2} \frac{m^2}{Q^2} + \frac{1}{6\pi^2}\frac{1+2\frac{m^2}{Q^2} - 8 \frac{m^4}{Q^4} }{\sqrt{1+4\frac{m^2}{Q^2}}}\artanh\left[\frac{1}{\sqrt{1+4\frac{m^2}{Q^2}}}\right]~. \label{eq:cont_VPinMomentumSpace_InfraredDivergence}
\end{align}
For $m\rightarrow 0$ this gives $\Pi(Q^2)- \Pi(Q^2/4) = \frac{1}{6\pi^2} \ln(2)$.

\subsection{Numerical results}

\begin{figure}[H]
    \centering
    \begin{subfigure}{0.49\textwidth}
    \includegraphics[width=\linewidth]{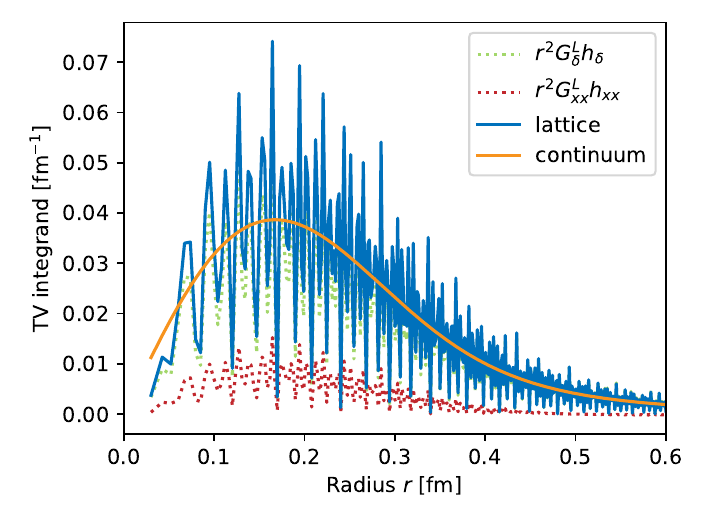}
    \end{subfigure}
    \begin{subfigure}{0.49\textwidth}
    \includegraphics[width=\linewidth]{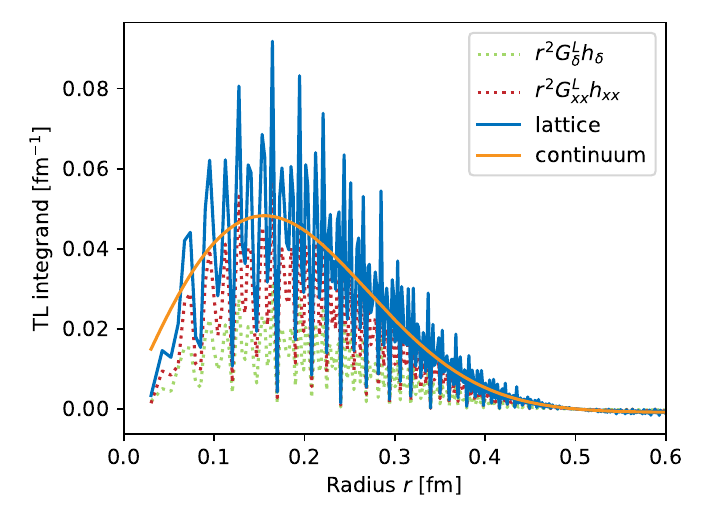}
    \end{subfigure}
    \begin{subfigure}{0.49\textwidth}
    \includegraphics[width=\linewidth]{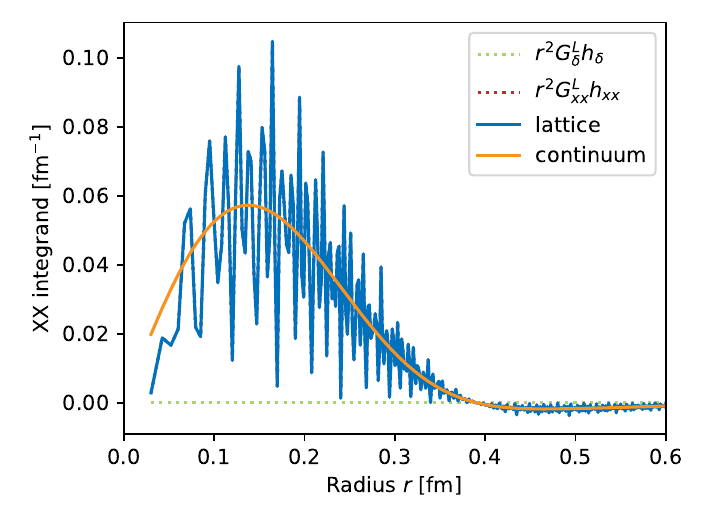}
    \end{subfigure}
    \begin{subfigure}{0.49\textwidth}
    \includegraphics[width=\linewidth]{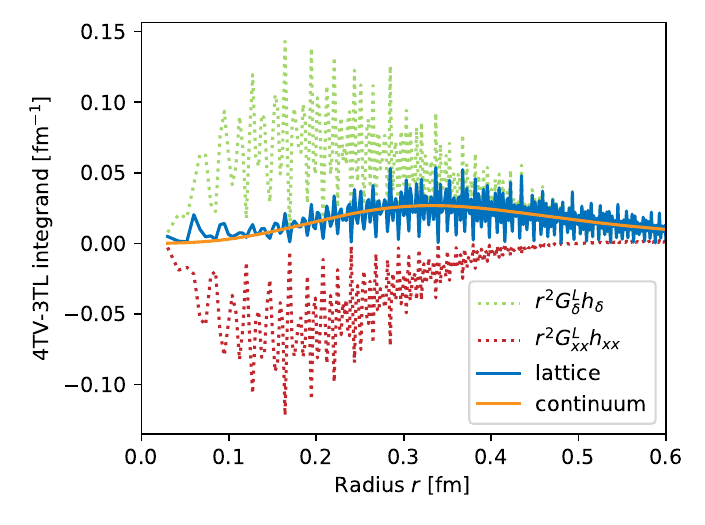}
    \end{subfigure}
    \caption{The continuum integrands of \autoref{eq:cont_SphericalCCSintegral} for different kernel functions (TV, TL, XX, and 4TV-3TL from top left to bottom right) are depicted, together with their lattice counterparts from \autoref{eq:latt_SphericalRiemannianSum_inclrR} at $a=\SI{0.03}{fm}$, $Q=\SI{5}{GeV}$ and $m_P = \SI{0}{GeV}$. The lattice result is also broken down into the individual summands (dotted lines) to highlight how the different kernel functions are composed. Note that for the XX integrand, only the XX part contributes.}
    \label{fig:LatticeIntegrands}
\end{figure}

As introduced in section \ref{sec:Introduction} we compute the CCS vacuum polarization for four different choices of the kernel functions $h_\delta$ and $h_{xx}$ from \autoref{eq:cont_SphericalCCSintegral} and \autoref{eq:latt_SphericalRiemannianSum_inclrR}. 
\begin{figure}[H]
    \centering
    \includegraphics[width=0.8\linewidth]{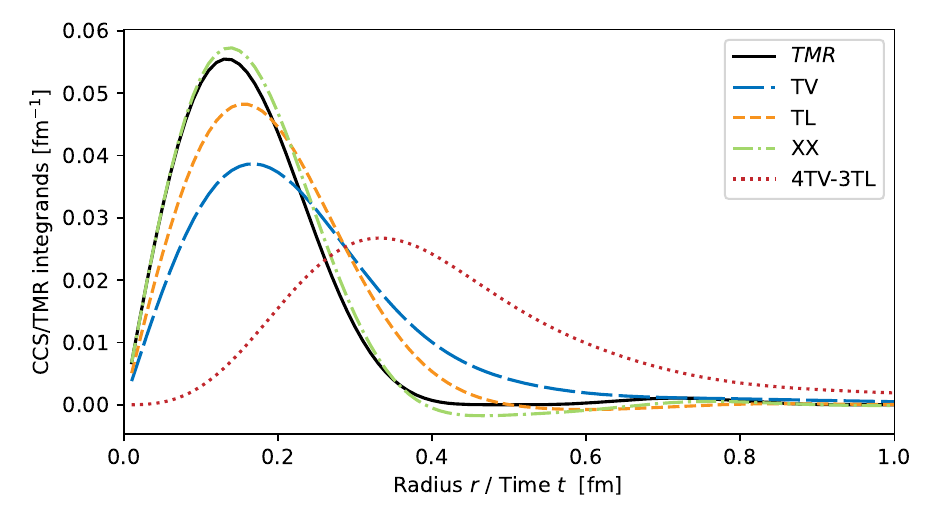}
    \caption{Continuum integrands as in \autoref{eq:cont_SphericalCCSintegral} for $m_P = \SI{0}{GeV}$ and $Q = \SI{5}{GeV}$. For comparison also the integrand of the TMR formula is depicted, where for purposes of plotting the radius $r$ of CCS is identified with the time coordinate $t$ of the TMR integral.}
    \label{fig:ContinuumIntegrands}
\end{figure}
The radial continuum integrands are depicted in \autoref{fig:ContinuumIntegrands}, where we see that they exhibit different properties regarding the slope at the origin and their decay for large $r$. For a discussion of the behavior of the integrands at large $r$ see Section \ref{sec:ComputationalStrategy}. 
Regarding the slope around the origin, especially, the $4TV-3TL$ kernel stands out, as it has no slope at the origin, which for TMR is considered  to be advantageous as it removes the region around $r=0$ with large lattice artifacts \cite{Kuberski2024}. However, as illustrated in \autoref{fig:LatticeIntegrands}, the CCS integrands are more complex than the TMR one: The vanishing slope of the $4TV-3TL$ stems from a cancellation of large but opposite individual contributions, which eventually lead to enhanced artifacts in the total integrand.

\begin{figure}[H]
    \centering
    \begin{subfigure}{0.49\textwidth}
    \includegraphics[width=\linewidth]{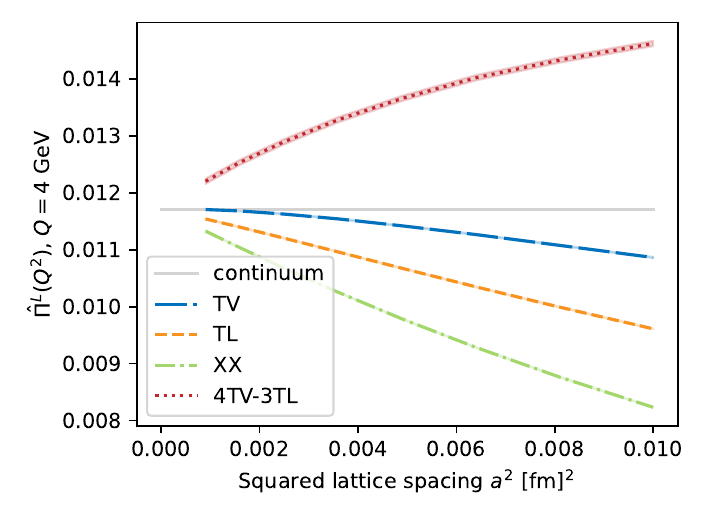}
    \end{subfigure}
    \begin{subfigure}{0.49\textwidth}
    \includegraphics[width=\linewidth]{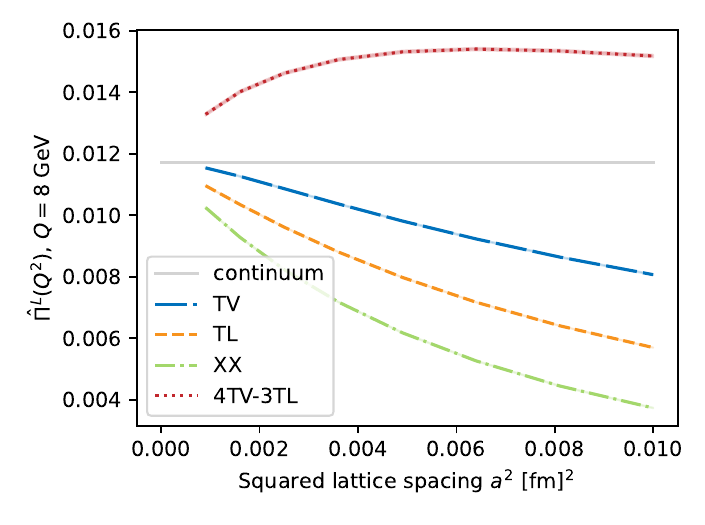}
    \end{subfigure}
    \caption{Continuum limits of $\hat{\Pi}^L(Q^2)$ at vanishing fermion mass, for different CCS kernel functions. On the left the continuum limit is shown for $Q=\SI{4}{GeV}$ is shown, on the right side for $Q=\SI{8}{GeV}$. The gray horizontal line represents the targeted continuum value.}
    \label{fig:MasslessVacPolCCS}
\end{figure}

\begin{figure}[H]
    \centering
    \begin{subfigure}{0.49\textwidth}
    \includegraphics[width=\linewidth]{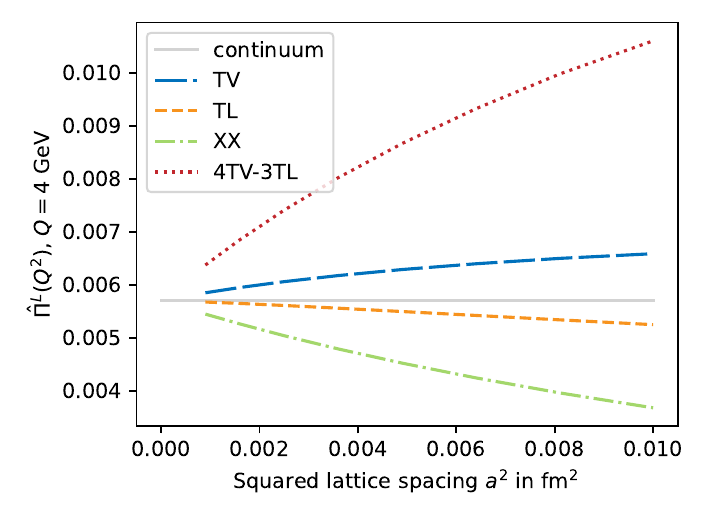}
    \end{subfigure}
    \begin{subfigure}{0.49\textwidth}
    \includegraphics[width=\linewidth]{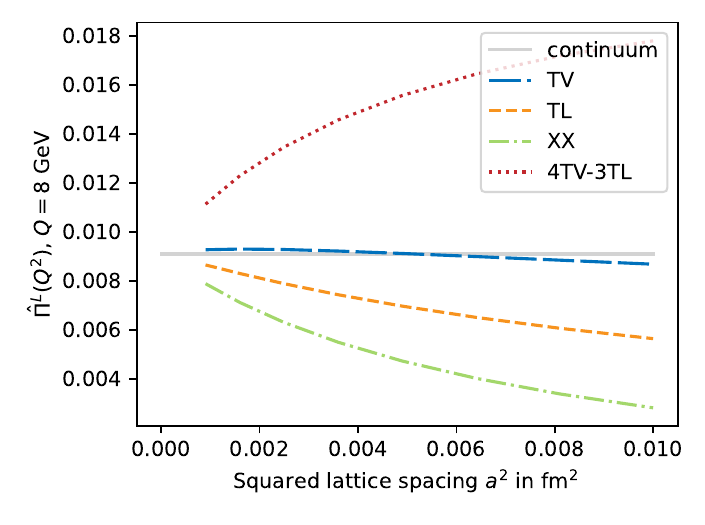}
    \end{subfigure}
    \caption{Continuum limits of $\hat{\Pi}^L(Q^2)$ at charm quark mass $m_P=\SI{1.27}{GeV}$, for different CCS kernel functions. On the left the continuum limit is shown for $Q=\SI{4}{GeV}$ is shown, on the right side for $Q=\SI{8}{GeV}$. The gray horizontal line represents the targeted continuum value.}
    \label{fig:MassiveVacPolCCS}
\end{figure}

Finally, \autoref{fig:MasslessVacPolCCS} and \autoref{fig:MassiveVacPolCCS} show the continuum limits of the CCS vacuum polarization for the analyzed kernels at $Q\in\{4,8\}$ GeV for massless and massive fermions. 
We see that the different kernel functions yield quite differently behaved continuum limits. The $TV$ kernel stands out for its small slope and curvature even at high energies, although the slightly bumpy or plateau-like region around $a\rightarrow0$ could complicate linear extrapolations for small $Q^2$. The $TL$ and $XX$ kernel turn out to be particularly useful for smaller energies $Q\lesssim\SI{3}{GeV}$ as they converge fast and seem to provide precise linear extrapolations. The traceless kernel appears as  the most robust choice throughout different energies.

Moreover, we observe that the CCS continuum limit can approach the target value from either below or above, depending on the kernel function. This raises the question whether an optimal kernel with a flat continuum limit exists, which is further discussed in \autoref{sec:ContLimitImprovement}.


\begin{figure}[H]
    \centering
    \includegraphics[width=0.8\linewidth]{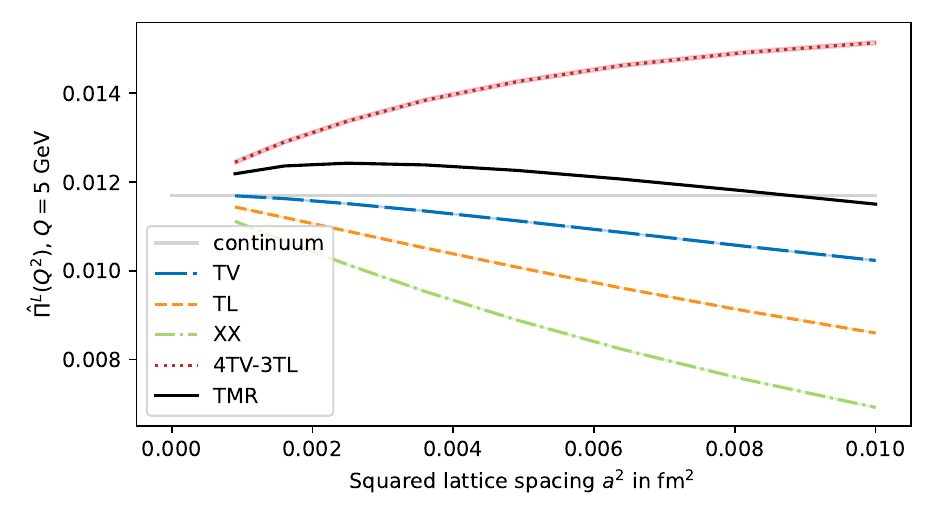}
    \caption{Comparison of the TMR continuum limit with CCS results from different kernel functions at vanishing quark mass and $Q=\SI{5}{GeV}$. The TMR data has been computed using \autoref{eq:latt_TMRcorrelator}.}
    \label{fig:VacPolCCSvsTMR}
\end{figure}

Remarkably, none of the continuum limits shows dominant logarithmic contributions as we would expect from the TMR \cite{Sommer2023}. For comparison,  \autoref{fig:VacPolCCSvsTMR} shows the corresponding TMR continuum limit  which clearly shows an overshoot and incipient turnover, which we attribute to the expected $a^2\ln(aQ)$ type cut-off effects. 
As it turns out, the cut-off effect analysis in the following section indeed confirms that in the CCS logarithmic artifacts can occur at most at order $a^4\ln(aQ)$ for the cases considered here.

\subsection{Cut-off effect analysis}
\label{sec:CutOffAnalysis}

To conclude this section we aim to understand the structure of the CCS continuum limit by an analytical investigation of the discretization artifacts. We focus on the logarithmically enhanced cut-off effects which have been reported for the TMR method \cite{Sommer2023}. Our main finding is that the CCS does not contain $a^2 \ln(aQ)$ artifacts due to cancellations in the angular integration which have already been observed in \autoref{sec:ExpansionWilsonPropagator}. We restrict the presentation of the cut-off effect analysis to the massless case, but remark that the absence of this artifact also holds for $m_P\neq 0$ as can be seen by dimensional arguments or from the explicit expressions in  \autoref{eq:Expansion_jmu(2)}--\ref{eq:Expansion_i(2)}. In general, non-zero masses can generate artifacts of the form  $a^k (\ln(am))^l$ coming from the Bessel functions in the propagator, which are, however, subleading if $m_P\ll Q$ and $am_P\ll 1 $. 

For the analysis, recall the CCS continuum and lattice expressions from \autoref{eq:cont_CCSintegral}--\ref{eq:latt_CCSintegral},
\begin{align*}
	\hat{\Pi}(Q^2) = \int \odif[order=4]{x} \, h_{\mu\nu}(Q,x)G_{\mu\nu}(x)~,\quad
    \hat{\Pi}^L (Q^2) = a^4 \sum\limits_{\substack{x\in\Lambda_4\\ r_0 < |x| < R}} h_{\mu\nu}(Q,x)G^L_{\mu\nu}(x) ~. 
\end{align*}
There are three steps contributing to the difference between lattice and continuum value,
\begin{align}
	\Delta\hat{\Pi}(Q^2) \coloneq \hat{\Pi}(Q^2) - \hat{\Pi}^L(Q^2) = \Delta_{rR} + \Delta_G + \Delta_{S} ~,
\end{align}
which are the truncation of the integration area $\Delta_{rR}$, the replacement of the correlator  with its lattice approximation $\Delta_G$ and the discretization of the integral as a sum $\Delta_S$. 

In both methods, TMR and CCS, the deviation $\Delta_{rR}$ caused by truncating the integration area is typically unproblematic and is generated by the missing infinite tail of the integral and possibly a cut at an inner radius $r_0$. While the first contribution is lattice spacing independent and has already been included as systematic error in  \autoref{sec:CCSVacPol}, the latter yields a polynomial in $(r_0Q)^2$ by expanding the kernel function. In our case, to account for leaving out the $x=0$ summand, a meaningful value for $r_0$ is the radius of a sphere with volume $a^4$, that is $ r_0 = \left(\frac{2}{\pi^2}\right)^{1/4} a$, such that $\Delta_{rR} = \Delta_R + \lo(a^2Q^2)$.

Replacing the continuum current correlator $G_{\mu\nu}$ with its lattice approximation $G^L_{\mu\nu}$ (or $G(t) \mapsto G^L(t)$ in TMR) is responsible for the logarithmic enhancement of lattice artifacts  in the TMR method \cite{Sommer2023}. As described in this reference the logarithm emerges by the linear scaling of the radial integrand. We isolate this part by rewriting 
\begin{align}
	\Delta_G = \left( \int\limits_{r_0}^{1/Q} +  \int\limits^R_{1/Q} \right) \odif[order=4]{x} \, h_{\mu\nu}(Q,x)\left(G_{\mu\nu}(x) - G^L_{\mu\nu}(x)\right)  ~
    \label{eq:a2loga_artifact_origin}
\end{align}
where integral over $Q^{-1}<r<R$ scales polynomially in $a^2$ by $G^L_{\mu\nu} = G_{\mu\nu} + a^2g_{\mu\nu}^{(2)}+ \lo(a^4)$. In fact, the second order correction even disappears after angular integration as has already been broadly discussed. Explicitly, with the results of \autoref{eq:Expansion_jmu(2)}--\ref{eq:latt_Gmunu}, one finds
\begin{align}
	g_{\delta}^{(2)} (x) &\coloneq \delta_{\mu\nu}g_{\mu\nu}^{(2)}(x)  = \frac{-40}{\pi^{4} r^{8}} (1-2\hat{x}^4)~,  \label{eq:Gdelta2}\\
    g_{xx}^{(2)} (x) &\coloneq\frac{x_\mu x_\nu}{x^2}g_{\mu\nu}^{(2)}(x) = \frac{20}{\pi^{4} r^{8}} (1-2\hat{x}^4)~.
    \label{eq:Gxx2}
\end{align}
The same argument also leads to the earlier mentioned absence of the $a^2\ln(aQ)$ term for $r<Q^{-1}$: Expanding the auxiliary kernel functions as $h(rQ) = c_0 (rQ)^2 + \lo( r^4Q^4) $ shows a linear scaling $\sim r$ of the radial continuum integrand. Inserting the expansion of $G^L_{\mu\nu}$ then reproduces the same situation as in \cite{Sommer2023}, where the integrand of the second order correction scales as $\sim r \cdot r^{-2}$ and hence produces a $a^2\ln(r_0 Q) \sim a^2\ln(a Q)$ artifact via integration. The crucial difference is that this artifact receives a prefactor of 0 from the angular cancellations.

While this explanation easily points out the main features of the logarithmic artifacts, for a slightly cleaner derivation which does not require expanding $G^L_{\mu\nu}$ for $a/r \gtrsim 1$ one can work with dimensionless quantities. To do so we substitute $u=\frac{a}{r}$ in the integral
 \begin{align}
	&\int\limits_{r_0}^{1/Q} \odif[order=4]{x} \, h_{\mu\nu}(Q,x)G^L_{\mu\nu}(x) = \int\limits_{r_0}^{1/Q} \odif{r}\odif{\Omega} \, r^5  \left(c_0^\delta r^2Q^2    + \lo\left(r^4Q^4\right) \right) G^L_\delta (r,\Omega) + \{xx\} \notag \\ 
    = &\int\limits_{aQ}^{a/r_0} \odif{u}\odif{\Omega} \,  \left( \frac{c_0^\delta a^2 Q^2 }{u^3}  + \lo\left(\frac{ a^4 Q^4 }{u^5}\right)\right)  \mathcal{G}^L_\delta (u,\Omega) + \{xx\}  \,,
\end{align}
where $\{xx\}$ denotes the analogue expressions for the $G_{xx}(x)$ part of the integral and  $\mathcal{G}_\delta^L(u,\Omega) = r^6 G_\delta^L(r,\Omega)$ is the dimensionless version of the correlator. At fixed order of $h(rQ)$ now all lattice spacing dependence comes from the boundary values which are inserted into the otherwise $a$-independent antiderivative. 
For  $a/r_0=\rm{const.}$ this implies that the upper bound of this integral produces polynomial artifacts only via the expansion of the kernel function and where all orders of the Wilson propagator contribute.
For the lower bound $aQ\rightarrow0$ on the other hand we can approximate the antiderivative by expanding the integrand around small $u$. But this is the exact same situation as discussed above, where the second order correction yields $0\cdot a^2\ln(aQ)$. 
For the subleading, higher orders of $h(rQ)$ one finds further polynomial contributions in $a^2Q^2$ and possible $a^kQ^k\ln(aQ)$ terms by dimensional reasoning. We conclude that $\Delta_G = \lo(a^2Q^2) + \lo\left(a^4Q^4\right)\ln(aQ)$.

\begin{figure}[H]
    \centering
    \begin{subfigure}{0.49\textwidth}
    \includegraphics[width=\linewidth]{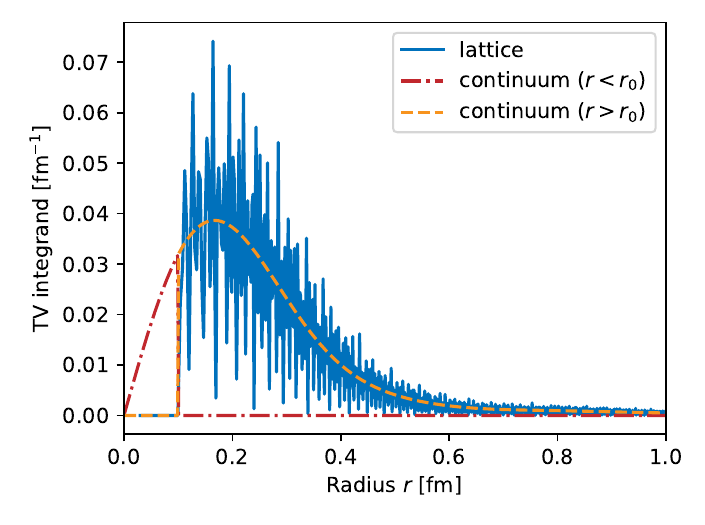}
    \end{subfigure}
    \begin{subfigure}{0.49\textwidth}
    \includegraphics[width=\linewidth]{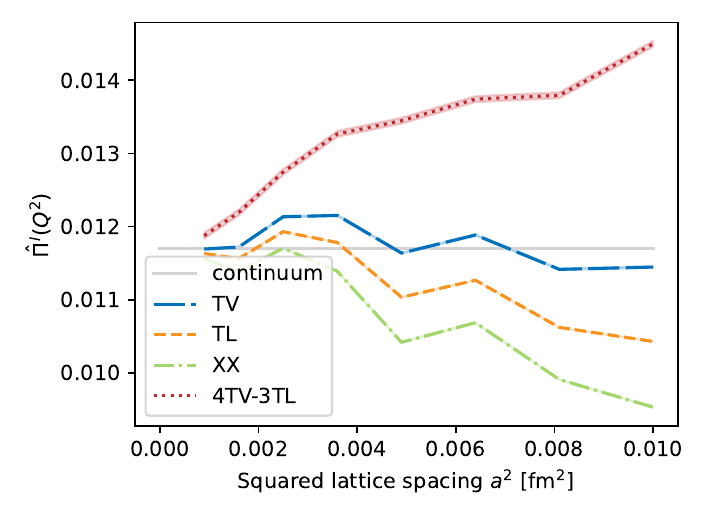}
    \end{subfigure}
    \caption{The figure shows how the continuum  limit, seen on the right, suffers from oscillations if the lattice integrand, depicted on the left, is cut off at an inner radius of fixed physical length, here $r_0=\SI{0.1}{fm}$. It illustrates why $r_0$ should be generally chosen as $\sim a$ and not physical. The missing integration area $r<r_0$ is supplemented by continuum results to ensure the correct continuum limit, in other words, the strategy from \autoref{sec:PPT_Improvement} has been used with $\Delta\rightarrow0$. The transverse kernel is shown at $Q=\SI{5}{GeV}$, zero fermion mass and at $a=\SI{0.03}{fm}$.}
    \label{fig:ContLimit_OscillationsInR0}
\end{figure}

Finally, we examine the discretization of the integral $\Delta_S$. While this effect is minor for the one-dimensional TMR integral, in the CCS it plays a major role, as suggested by \autoref{fig:LatticeIntegrands}. Especially, the periodic fluctuations that are beneficial for $\Delta_G$ need to be investigated for the Riemann sum as they cannot be fully captured by lattice cubature formulas. Our most important finding regarding this question is that $\Delta_S$ mostly mimics the features of $\Delta_G$ so that the main conclusions from the above analysis remain valid. As the calculations are rather involved, we stick to a qualitative analysis up to second order of  $G^L_{\mu\nu} \approx  G_{\mu\nu} + a^2 g^{(2)}_{\mu\nu}$. We start with Poisson's formula which lets us write 
\begin{align}
	\Delta_{S}  = \sum_{\substack{ n \in \Z^4\\ n \neq 0 }}  \int\limits_{r_0}^{R} \odif[order=4]{x} h_{\mu\nu}(Q,x)G^L_{\mu\nu}(x) \e^{-\i \frac{2\pi n}{a}x}~. 
	\label{eq:SummationError_Poisson}
\end{align}
By convergence it suffices to consider a finite sum which lets us fix $n$ for the following considerations. For the zeroth order $G_{\mu\nu}$ the resulting integral can be rewritten with the Gegenbauer methods described in \autoref{app:Gegenbauer}. As the expression $h_{\mu\nu}(Q,x)G_{\mu\nu}(x)$ is radially symmetric, its angular contribution equals the constant Gegenbauer polynomial $C_0(x)=1$ and angular integration projects onto the first Bessel function $J_1$ from the Fourier factor, see \autoref{eq:GegenbauerExp_FourierFactor}, 
\begin{align}
	\Delta_{S,n}^{(0)} = \int\limits_{r_0}^{R} \odif{r}~ r^5 (\tilde{h}_\delta(rQ) G_\delta(r) + \tilde{h}_{xx}(rQ) G_{xx}(r)) 2\pi^2 \frac{2 a}{2\pi |n| r } J_1\left(\frac{2\pi |n| r}{a}\right)~.
\end{align}
For small $r$ the integrand starts as $\sim r$ which is generally unproblematic. For large $r$ on the other hand one can approximate the Bessel function by $J_m(z) \sim  \frac{1}{\sqrt{z}} \cos(z-\varphi_m)$ with $\varphi_m\in\R$. These oscillations mainly speed up  the convergence of the integral as compared to the bare CCS integrand but do not introduce major complications: The only novelty is that rigid bounds can lead to oscillations in $R/a$ or $r_0/a$, which in our case are negligible, as the integrand has largely converged by $r=R$ and the ratio $r_0/a$ is constant. Note, however, that if $r_0$ would be chosen as physical length scale or $R$ would be too small, such oscillations need to be taken into account. For an illustration of such effects see \autoref{fig:ContLimit_OscillationsInR0}.

For the corresponding analysis of the second order term $g^{(2)}_{\mu\nu}$ we write the angular parts of $g^{(2)}_{\delta}$ and $g^{(2)}_{xx}$ as $(1-2\hat{x}^4) = \frac{-1}{8}\sum_\mu C_4(\hat{x}_\mu)$ where $\hat{x} = \frac{x}{|x|}$. Therefore, angular integration in this case projects out the fifth Bessel function instead of the first, 
\begin{align}
    \Delta_{S,n}^{(2)} = \frac{a^2}{8} \sum_\mu C_4(\hat{n}_\mu)  \int\limits_{r_0}^{R} \odif{r}~ r^5 (\tilde{h}_\delta(rQ) g^{(2)}_\delta(r) + \tilde{h}_{xx}(rQ) g^{(2)}_{xx}(r)) 2\pi^2 \frac{2 a}{2\pi |n| r } J_5\left(\frac{2\pi |n| r}{a}\right)~.\notag
\end{align}
While, again, the integral appears to be rather well-behaved for larger $r$, at small $r\lesssim a$ something interesting happens. Because we have $J_5\sim r^5$ the overall integrand starts as $\sim r^4$ which is unproblematic. However, if we had $J_1$, which could have occurred if $g^{(2)}_{\mu\nu}$  contained monopole contributions $\sim C_0(x)$, the integrand would scale like $\sim r^{-1}$, yielding logarithmic artifacts. When extending the analysis towards higher orders of the kernel function and the correlator itself, one observes similar patterns as in $\Delta_G$. Again, $a^k\ln(aQ)$-effects can only occur whenever there are monopole contributions $g^{(k)}_\delta,g^{(k)}_{xx} \propto C_0$ leading to integrals of the form $a^k \int \odif{z} z^{-(n+1)} J_n(z)$. 

We conclude that also the replacement of the integral by the Riemann sum does not generate $a^2\ln(aQ)$ artifacts and possible oscillations at the boundary can be neglected in our setup, but should be kept in mind for different choices of $r_0,R$. Still, as illustrated by \autoref{fig:LatticeIntegrands} the actual size of $\Delta_S$ depends strongly on the specific linear combination of $G^{L}_\delta$ and $G^{L}_{xx}$. It is therefore very variable and hard to predict and has to be considered a dominating source of lattice artifacts, which is a crucial difference from TMR. In the next section we discuss the implications of this observation for possible improvement schemes of the continuum limit.

\section{Improvement of the continuum limit}
\label{sec:ContLimitImprovement}

To improve the continuum limit of the CCS, we discuss three complementary approaches, that can partially be implemented in full lattice QCD calculations to enhance their precision. First, we discuss two well-known schemes that aim to remove major lattice artifacts by partially substituting the lattice integrand with perturbative results. Both schemes mainly encounter cut-off effects from radial integration, while the angular contributions are only addressed indirectly. The third scheme accounts for the specific property of the CCS method that the integration kernel is not fixed and aims to balance the cut-off effects. While this scheme still requires further investigation to see how suitable it is for full lattice QCD, it strengthens the impression from \autoref{sec:MathFrame} that the CCS offers possibilities to control the continuum extrapolation to a high degree. 

We restrict the following discussion of the improvement schemes to $Q=\SI{5}{GeV}$ at vanishing quark mass as a representative case.

\subsection{Position space perturbation theory}
\label{sec:PPT_Improvement}
Our first approach is to replace the integrand at short distances by perturbative results which in our case corresponds to the continuum integrand. We follow the steps from \cite{Blum2023} and define the smeared step function
\begin{align}
	\theta(r,r',\Delta) \coloneq \frac{1}{2} \left[1 + \tanh\left(\frac{r-r'}{\Delta}\right)\right] \underset{\Delta \rightarrow 0}{\longrightarrow} \vartheta(r-r') 
\end{align}
where $\vartheta$ is the usual Heaviside function. We further define the quantities
\begin{align}
	d(Q^2, r) &= \int_{\R^4} \odif[order=4]{x} h_{\mu\nu}(Q,x) G_{\mu\nu}(x) \left( 1 - \theta(|x|,r,\Delta) \right) \label{eq:ppt_d} \\
	\hat{\Pi}^L_\theta (Q^2, r,\infty) &= a^4 \sum_{x\in\Lambda_4} h_{\mu\nu}(Q,x) G^L_{\mu\nu}(x) \theta(|x|,r,\Delta) ~.
\end{align}
such that their sum yields the improved estimator $	\hat{\Pi}^I(Q^2) \coloneq \hat{\Pi}^L_\theta (Q^2, r_0) + d(Q^2, r_0)$.

\begin{figure}[H]
    \centering
    \begin{subfigure}{0.49\textwidth}
    \includegraphics[width=\linewidth]{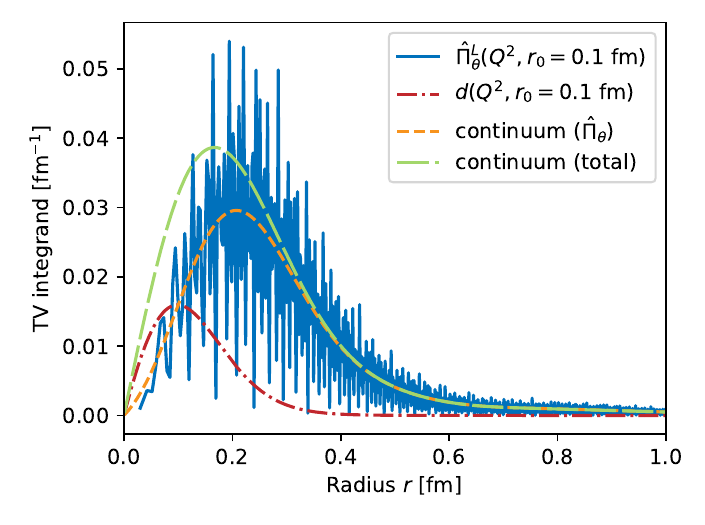}
    \end{subfigure}
    \begin{subfigure}{0.49\textwidth}
    \includegraphics[width=\linewidth]{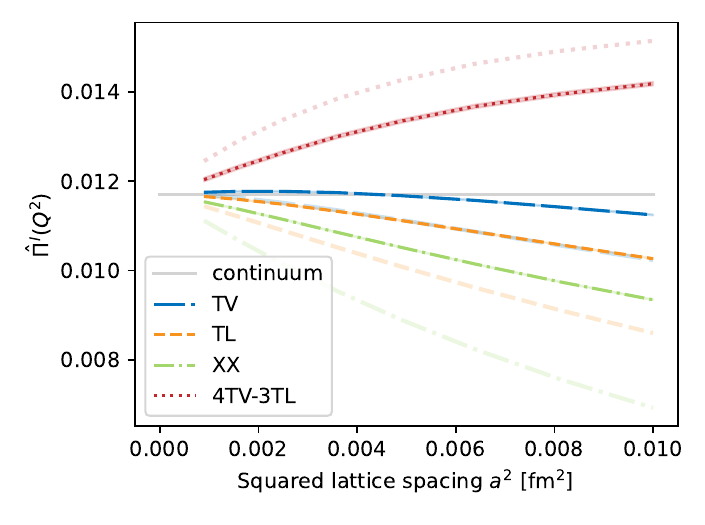}
    \end{subfigure}
    \caption{Results for $\hat{\Pi}^I(Q^2)$ at $Q=\SI{5}{GeV}$ and zero fermion mass.
    The left plot shows the radial integrands of $d$, $\hat{\Pi}^L_\theta$ and $\hat{\Pi}$ for the $TV$ kernel function and $a=\SI{0.03}{fm}$.  On the right the improved continuum limits for $r_0 = \SI{0.1}{fm}$ are shown. For comparison the original,  unimproved data is drawn in lighter shades.}
    \label{fig:ppt_results}
\end{figure}

The respective integrands are depicted in \autoref{fig:ppt_results} on the left. In our calculation we use $\Delta = \SI{0.15}{fm}$, which is larger than the period of oscillations of the lattice integrand and therefore yields a smooth transition between both contributions. This is important to avoid the oscillations in the continuum limit which have been observed in \autoref{sec:CutOffAnalysis}.

Results for $\hat{\Pi}^I$ are shown in \autoref{fig:ppt_results} on the right. 
We see that due to the improvement almost all points in the continuum limit moved closer to the continuum value and a plateau around the origin emerges. In the case of the TV kernel this plateau region is most pronounced and slightly overestimates the continuum value. We observe similar properties as in the case depicted here across different values for  $\SI{2}{GeV} \leq Q^2 \leq \SI{8}{GeV}$ and $\SI{0.05}{fm} \leq r_0 \leq \SI{0.2}{fm}$.

\subsection{Momentum space perturbation theory}
\label{sec:MPT_Improvement}
\begin{figure}[H]
    \centering
    \begin{subfigure}{0.49\textwidth}
    \includegraphics[width=\linewidth]{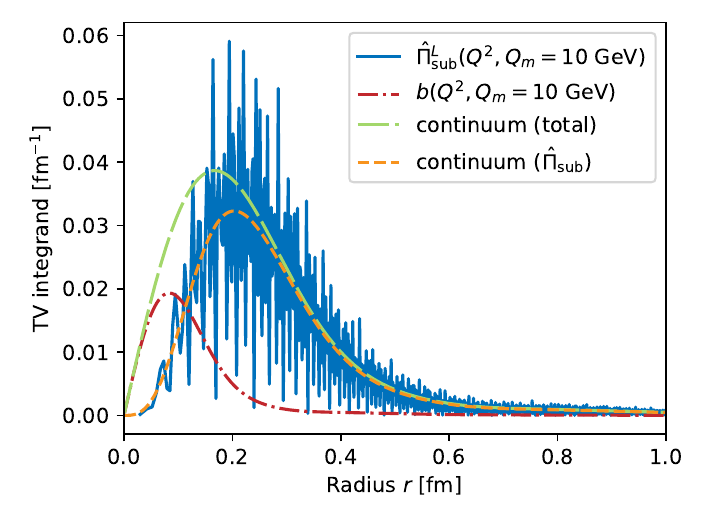}
    \end{subfigure}
    \begin{subfigure}{0.49\textwidth}
    \includegraphics[width=\linewidth]{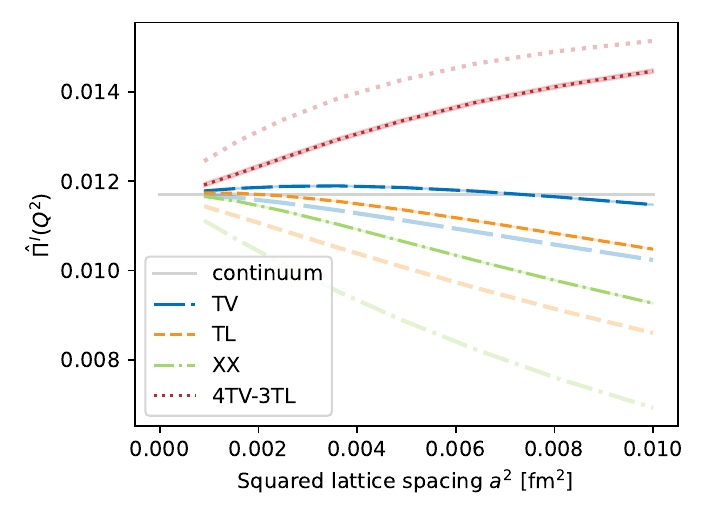}
    \end{subfigure}
    \caption{Results for $\hat{\Pi}^I(Q^2)$ at $Q=\SI{5}{GeV}$ and zero fermion mass.
    The left plot shows the radial integrands of $b$,  $\hat{\Pi}^L_{\text{sub}}$ and $\hat{\Pi}$  for the $TV$ kernel function and $a=\SI{0.03}{fm}$.  On the right the improved continuum limits for $Q_m = \SI{10}{GeV}$ are shown. For comparison the original, unimproved data is drawn in lighter shades.}
    \label{fig:mpt_results}
\end{figure}

This approach is qualitatively similar to the previously discussed case, but uses momentum space perturbation theory, that is exact results in our case. Following \cite{Kuberski2024}, for each CCS kernel function $h(rQ)$ we define the subtracted kernel 
\begin{align}
	h_{\text{sub}}(r,Q,Q_m) = h(rQ) - \frac{Q^2}{Q_m^2} h(rQ_m)
\end{align}
where $Q_m>Q$ is some high energy scale. This subtracted kernel scales as $\lo(r^4)$ around the origin. The bias introduced by the subtraction can then be corrected using perturbative results and we recover an improved estimator $\hat{\Pi}^I(Q^2)  = \hat{\Pi}^L_{\text{sub}}(Q^2)  + b(Q,Q_m) $ from the quantities
\begin{align}
    \hat{\Pi}^L_{\text{sub}}(Q^2) &\coloneq  a^4 \sum_{x\in\Lambda_4} h^{\text{sub}}_{\mu\nu}(Q,x) G^L_{\mu\nu}(x)  = \hat{\Pi}^L(Q^2) - \frac{Q^2}{Q_m^2}\hat{\Pi}^L (Q_m^2) \\
	b(Q,Q_m) &\coloneq \frac{Q^2}{Q_m^2} \int\limits_{\R^4} \odif[order=4] {x} \, G_{\mu\nu}(x) h_{\mu\nu}(x,Q_m) = \frac{Q^2}{Q_m^2}\hat{\Pi}(Q_m^2) ~.
\end{align}
The modified integrands of $\hat{\Pi}^L_{\text{sub}}(Q^2)$ for the TV kernel are shown in  \autoref{fig:mpt_results}, where we see that the subtracted kernel exhibits no slope at the origin. In comparison with the above approach the integrand of $b(Q^2, Q_m)$ is more peaked than the quantity $d(Q^2, r_0)$ from \autoref{eq:ppt_d}. 

On the right hand side of \autoref{fig:mpt_results} the continuum limit of the improved estimator $\hat{\Pi}^I(Q^2)$ is shown. The results are mostly similar to the improvement scheme based on position space perturbation theory,  although the overshoot of the $TV$ kernel is even more pronounced here.

\subsection{Kernel variation}
\label{sec:Kernel_Improvement}

Finally, we want to discuss how the flexibility of the CCS integration kernel can be exploited to control the continuum limit. To start with, note that any linear combination of CCS kernels with coefficients summing up to $1$ gives another valid CCS kernel. Therefore, we define a 
a generalized CCS estimator for the vacuum polarization as 
\begin{align}
	\hat{\Pi}^L_{CCS} (u,v) \coloneq u \hat{\Pi}^L_{TV} +v \hat{\Pi}^L_{TL} +w\hat{\Pi}^L_{XX}  \label{eq:GeneralCCS}
\end{align}
with $u,v,w \in \R$ and $w=1-u-v$. By the above analysis, each parameter set $u,v$ is expected to yield a structurally identical continuum limit. 

In the first place, one can exploit the variability of the kernel function to asses the systematic error of the extrapolation. For this purpose it can already be enough to look at the standard kernels or, in other words, the generalized CCS estimator $\hat{\Pi}^L_{CCS} (u,v)$ with parameters $(u,v) \in \{(1,0),(0,1),(0,0)\}$ and compare their extrapolated results. Imposing continuity in $u,v$ and $Q^2$ and varying those parameters could help constraining the extrapolation even more. 

\begin{figure}[H]
    \centering
    \begin{subfigure}{0.49\textwidth}
    \includegraphics[width=\linewidth]{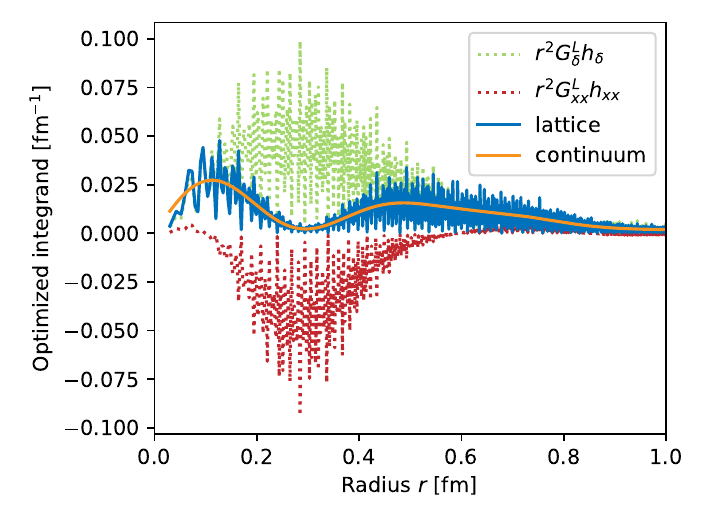}
    \end{subfigure}
    \begin{subfigure}{0.49\textwidth}
    \includegraphics[width=\linewidth]{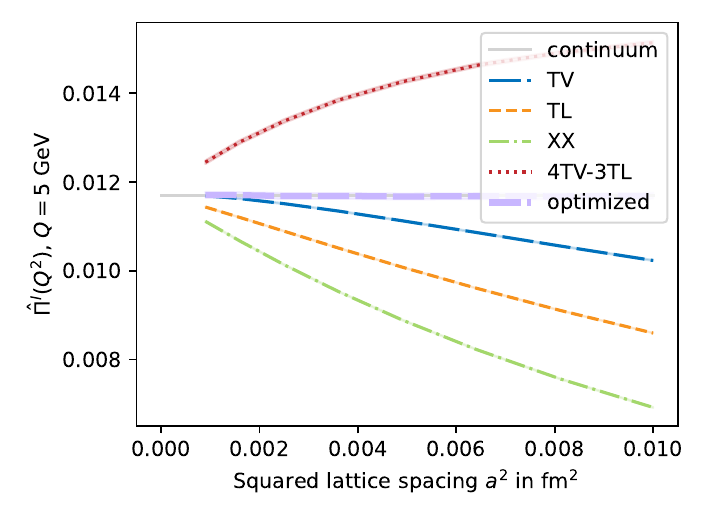}
    \end{subfigure}
    \caption{Results for $\hat{\Pi}^I(Q^2)$ at $Q=\SI{5}{GeV}$ and zero fermion mass are shown.
    The left plot shows the radial lattice and continuum integrands of the optimized CCS kernel function at $a=\SI{0.03}{fm}$. The lattice result is also broken down into the individual summands (dotted lines) to highlight how the integrand is composed. On the right the continuum limits of the originally considered and the optimized kernel functions are shown.}
    \label{fig:ImprovedCCS_massless}
\end{figure}

On the other hand, unless there are reasons to prefer a certain choice of CCS kernel over the others, one can also aim for an optimized kernel function with a flat continuum limit, such as depicted in \autoref{fig:ImprovedCCS_massless}. To construct this optimized kernel function
let $\langle \hat{\Pi}^L \rangle_{A}$ denote the average of $\hat{\Pi}^L$ among all available lattice spacings $a\in A$. Then the parameter
\begin{align}
	\chi^2 (u,v) = \sum_{a\in A}  \left( \hat{\Pi}^L_{CCS}(u,v)  - \left\langle \hat{\Pi}^L_{CCS}(u,v) \right\rangle_{A} \right)^2 
    \label{eq:chi_squared_kernel_optimization}
\end{align}
is a measure for the slope and the stability of the continuum limit of $\hat{\Pi}^L$. By minimizing this two-dimensional function $\chi^2 (u,v)$ we expect to find a kernel with a small slope. In order to avoid over-pronouncing uncertainties of individual results we constrain the parameters $|u|,|v|,|w|$ to moderate sizes of $\lesssim 10$. 
To stabilize the fit we minimize \autoref{eq:chi_squared_kernel_optimization} simultaneously for $Q=2,3,...,\SI{8}{GeV}$. We obtain
$u_{\rm{opt}} = 5.088$, $v_{\rm{opt}} = -7.207$, $w_{\rm{opt}} = 3.119$, and the outcome is depicted in \autoref{fig:ImprovedCCS_massless}. We see a strong improvement of the continuum limit which clearly outperforms the above approaches. Over the range of considered values for $Q$, we find deviations of $\left\langle\hat{\Pi}^L_{CCS}(u_{\rm{opt}},v_{\rm{opt}}) \right\rangle_{A}$ from the continuum value by 0.01\% to 0.5\% which in all cases are smaller than the systematic error assumed in our analysis.

The question that remains is how to transfer these results towards full lattice QCD calculations. We propose two ways of proceeding but also remark that this question requires further investigation.

In the first place, one can use the results $u_{\rm{opt}},v_{\rm{opt}}$ of the present analysis as a tree-level improvement strategy for the full extrapolation. 

Moreover, one can perform the minimization of $\chi^2$ directly on lattice QCD data. A crucial difference from our tree-level calculation is that we were able to use eight lattice spacings, whereas most lattice QCD calculations use only about four different values for $a$. Additionally, we stabilized the fit by including seven different virtualities, which in our scale-free theory yields a total of $7\cdot8=56$ points in the fit  (although the points might not all be independent). To address this limitation, we first remark that in an ideal setting, and assuming that the continuum limit exhibits at most one extremum, already $|A|=3$ is enough to find a flat extrapolation. We can partially confirm this idealized observation in the sense that we also ran the optimization on sets of four lattice spacings for a single $Q^2$ and still saw reasonable results. However, the optimization was less stable and there is a potential risk of underestimating the actual systematic error due to the flatness of the result. This is why a direct application of this procedure alone cannot yet be recommended. Nevertheless, as the above results clearly reveal a considerable potential, it is worth investigating this strategy in more detail. For example, in our case it helped a lot to include multiple values of $Q^2$ into the fit. In full lattice QCD this could be imitated by imposing a continuous $Q^2$-dependence of $u_{\rm{opt}}, v_{\rm{opt}}$ or including a functional form for the $Q^2$-dependence in the fit.

All in all, there are reasons to believe that this procedure can be modified such that it also works for usual lattice QCD calculations, but  additional sanity checks and further investigations remain necessary.

\section{Conclusion}

We have analyzed the cut-off effects of the CCS hadronic vacuum polarization at tree-level in lattice perturbation theory. Our core result is that we do not find $a^2\ln(aQ)$ artifacts, which are known to complicate extrapolations in the established TMR method. The absence of these artifacts was found to originate in periodic angular fluctuations of the lattice correlator which represent the fundamental difference between the CCS and TMR methods. Furthermore, we summarized and examined different improvement schemes for the continuum limit, all of which yielded good improvement of the extrapolation. As a proof of concept we also showed that the CCS kernel can in principle be tuned to achieve an essentially flat extrapolation by exploiting the inherent flexibility of the CCS method. 

On the way to deriving these results we provided a methodological framework to translate momentum space continuum expansions into position space. As examples we reproduced the well-known results for the standard scalar lattice propagator and newly derived the $\lo(a^2)$ corrections to the Wilson propagator. Due to its general formulation we expect a wide range of applicability and could deduce two general observations that guarantee, under certain conditions, an artifact-free discretization of space-time integrals on the lattice. We take these findings to indicate that CCS-like methods have great potential to improve the control of the continuum limit in lattice QCD calculations of precision quantities.

\section*{Acknowledgments}
We thank Julian Parrino, Vadim Kostrykin and Yannick Witzky for fruitful discussions.
C.T. is supported by the Deutsche Forschungsgemeinschaft through project
No.~514321794 (CRC1660: Hadrons and Nuclei as discovery tools).

\section*{AI use statement}
Anthropic's Claude was helpful in streamlining the argument surrounding \autoref{eq:taylora2k} to \autoref{eq:angularavgzero}, and a local installation of DeepSeek in checking the final draft for potential errors. Otherwise, both the arguments and the text are the authors' without generative AI assistance.

\providecommand{\href}[2]{#2}\begingroup\raggedright\endgroup

\newpage
\section*{Appendix}
\appendix

\section{Kernel functions}
\label{app:KernelFunctions}

A general CCS kernel for the vacuum polarization formula in \autoref{eq:cont_CCSintegral} or \autoref{eq:cont_SphericalCCSintegral} can be written as 
\begin{align}
    h_{\mu\nu}(Q,x) = x^2 \left( \delta_{\mu\nu} h_\delta ( |x||Q| ) + \hat{x}_\mu \hat{x}_\nu h_{xx}( |x||Q| ) \right)~.
\end{align}
While in our computations we use the subtracted vacuum polarization $\Pi(Q^2) - \Pi(Q^2/4)$, in the literature one often encounters the quantity
\begin{align}
	\Pi(Q^2) - \Pi(0)  &= \int \odif[order=4]{x} \, H_{\mu\nu}(Q,x)G_{\mu\nu}(x) \notag\\
    &= 2\pi^2 \int\limits_{0}^\infty \odif{r}  r^3  \left( G_\delta (r) r^2 H_\delta(rQ) + G_{xx} (r) r^2 H_{xx}(rQ) \right)~.
\end{align}
which we respect in our notation by distinguishing between capital and lower case letters like $h(x,Q) \coloneq H(x,Q) - H(x,Q/2)$. For $\Pi(Q^2) - \Pi(0)$ we find the formulas for the transverse, traceless and $XX$ kernel in \cite{Ce2018,Chao2023a,Meyer2017} as
\begin{align}
	H_{\mu\nu}^{TV}(x,Q) &= x^2 \left(-\delta_{\mu\nu} H_1 ( |x||Q| ) + \hat{x}_\mu \hat{x}_\nu H_2( |x||Q| ) \right) \label{eq:DefTVkernel} \\
	H_{\mu\nu}^{TL}(x,Q) &= x^2 \left(-\delta_{\mu\nu} H_2 ( |x||Q| ) + 4 \hat{x}_\mu \hat{x}_\nu H_2( |x||Q| ) \right) \label{eq:DefTLkernel} \\
	H_{\mu\nu}^{XX}(x,Q) &= x^2  \hat{x}_\mu \hat{x}_\nu \left(H_2( |x||Q| ) + H_3( |x||Q| ) \right) \label{eq:DefXXkernel}
\end{align}
We refer to the $H_i$ as auxiliary functions. Their analytic form is
\begin{align}
	\tilde{H}_1 (z) &= \frac{z^2}{4608} \left[ 24\ _2F_3\left(1,1;2,3,3;-\frac{z^2}{4}\right) -20\ _2F_3\left(1,1;2,3,4;-\frac{z^2}{4}\right) \right. \notag \\
	&\qquad \left. + 3\ _2F_3\left(1,1;2,3,5;-\frac{z^2}{4}\right) \right] \\ 
	\tilde{H}_2 (z) &= \frac{z^2}{1152} \left[ 6\ _2F_3\left(1,1;2,3,3;-\frac{z^2}{4}\right) -8\ _2F_3\left(1,1;2,3,4;-\frac{z^2}{4}\right) \right. \notag \\
	&\qquad \left. + 4\  _2F_3\left(1,1;2,4,4;-\frac{z^2}{4}\right)  -\  _2F_3\left(1,1;2,4,5;-\frac{z^2}{4}\right) \right] \\
	\tilde{H}_3 (z) &= 2 H_1 (z) + \frac{z^2}{2304} \left[ 24\  _2F_3\left(1,2;2,3,3;-\frac{z^2}{4}\right)  \right. \notag  \\
	&\qquad \left. -20\  _2F_3\left(1,2;2,3,4;-\frac{z^2}{4}\right) + 3\  _2F_3\left(1,2;2,3,5;-\frac{z^2}{4}\right) \right] ~.
\end{align}
These auxiliary functions are linear combinations of the generalized hypergeometric functions $_pF_q$ which are summarized in \cite{Askey2010}. They are formally defined for $p,q\in\N$,  $\alpha_i,\beta_j \in \R^+_0$ and $z \in\R$ as 
\begin{align}
	_pF_q(\alpha_1,...,\alpha_p;\beta_1,...,\beta_q; z) \coloneq \sum_{k = 0}^\infty \frac{(\alpha_1)_k ... (\alpha_p)_k}{(\beta_1)_k ... (\beta_q)_k} \frac{z^k}{k!}
\end{align}
with the Pochhammer symbols $(\alpha)_k \coloneq \frac{\Gamma(\alpha+k)}{\Gamma(\alpha)}$ and the Gamma function $\Gamma$. It is known that this power series is convergent for all $z\in\R$ if $p\leq q$, so in particular also for $_2F_3$. 

Note that in \cite{Ce2018,Chao2023a} the function $H_3$ is given as the derivative $H_3(z) = z H_1'(z)$. To obtain the form of \autoref{eq:DefXXkernel} it has been evaluated with the help of the identity 
\begin{align}
	&\odv{}{z}\ _pF_q(\alpha_1,...,\alpha_j,...,\alpha_p;\beta_1,...,\beta_q; z) \\
	= &\frac{\alpha_j}{z} \big[\ _pF_q(\alpha_1,...,\alpha_j+1,...,\alpha_p;\beta_1,...,\beta_q; z)  -\ _pF_q(\alpha_1,...,\alpha_j,...,\alpha_p;\beta_1,...,\beta_q; z)  \big] \notag
\end{align}
which holds for $j\in\{1,...,p\}$ with $a_j \neq 0$ and $z\neq0$.
     
\section{Weight function of the radial Riemann sum}
\label{app:WeightsSphericalRiemann}

\begin{figure}[H]
	\centering
	\begin{subfigure}{0.45\textwidth}
		\centering
		\begin{tikzpicture}[scale=0.7]
            \definecolor{tempcolor1}{RGB}{0 113 188}
            \definecolor{tempcolor2}{RGB}{0 169 157}
            \definecolor{tempcolor3}{RGB}{163 215 107}
            \definecolor{tempcolor4}{RGB}{255 219 24}
            \definecolor{tempcolor5}{RGB}{247 147 30}
            \definecolor{tempcolor6}{RGB}{193 39 45}
			\foreach \x / \y in {-0.5/-0.5}{%
				\fill[tempcolor1] (\x-0.5,\y-0.5) rectangle ++(1,1);}
			\foreach \x/\y in {-1.5/-0.5,0.5/-0.5,-0.5/-1.5,-0.5/0.5}{%
				\fill[tempcolor2] (\x-0.5,\y-0.5) rectangle ++(1,1);}
			\foreach \x/\y in {-1.5/-1.5,0.5/-1.5,-1.5/0.5,0.5/0.5}{%
				\fill[tempcolor3] (\x-0.5,\y-0.5) rectangle ++(1,1);}
			\foreach \x/\y in {-2.5/-0.5,1.5/-0.5,-0.5/-2.5,-0.5/1.5}{%
				\fill[tempcolor4] (\x-0.5,\y-0.5) rectangle ++(1,1);}
			\foreach \x/\y in {-2.5/-1.5,1.5/-1.5,-1.5/-2.5,0.5/-2.5, -2.5/0.5,1.5/0.5,-1.5/1.5,0.5/1.5}{%
				\fill[tempcolor5] (\x-0.5,\y-0.5) rectangle ++(1,1);}
			\foreach \x/\y in {-2.5/-2.5,1.5/-2.5,-2.5/1.5,1.5/1.5}{%
				\fill[tempcolor6] (\x-0.5,\y-0.5) rectangle ++(1,1);}
			\draw[color=white] (-2.99,-2.99) grid (1.99,1.99);
			\draw[arrows=->] (-3.3,-0.5) -- (2.3,-0.5);
			\draw[arrows=->] (-0.5,-3.3) -- (-0.5,2.3);
			\foreach \x in {-2.5,-1.5,-0.5,0.5,1.5}{%
				\foreach \y in {-2.5,-1.5,-0.5,0.5,1.5}{%
					\fill[black] (\x,\y) circle (2pt);}%
			}
		\end{tikzpicture}
	\end{subfigure}
	\begin{subfigure}{0.45\textwidth}
		\centering
		\begin{tikzpicture}[scale=0.7]
            \definecolor{tempcolor1}{RGB}{0 113 188}
            \definecolor{tempcolor2}{RGB}{0 169 157}
            \definecolor{tempcolor3}{RGB}{163 215 107}
            \definecolor{tempcolor4}{RGB}{255 219 24}
            \definecolor{tempcolor5}{RGB}{247 147 30}
            \definecolor{tempcolor6}{RGB}{193 39 45}
			\foreach \radius / \farbe in {2.83/tempcolor6, 2.59/tempcolor5,2.04/tempcolor4,1.70/tempcolor3,1.26/tempcolor2, 0.56/tempcolor1}{%
				\draw[color=white,fill=\farbe] (-0.5,-0.5) circle (\radius);%
			}
			\draw[arrows=->] (-3.3,-0.5) -- (2.3,-0.5);
			\draw[arrows=->] (-0.5,-3.3) -- (-0.5,2.3);
			\foreach \x in {-2.5,-1.5,-0.5,0.5,1.5}{%
				\foreach \y in {-2.5,-1.5,-0.5,0.5,1.5}{%
					\fill[black] (\x,\y) circle (2pt);
			}}
		\end{tikzpicture}
	\end{subfigure}
	\caption{Visualization of the $2$-dimensional Riemann sum interpreted as a midpoint rule (left) and as spherically symmetric integration (right). The radii on the right hand side are chosen such that the colored areas  have the same size in both diagrams.}
	\label{fig:RiemannSumSphericalCoordinates}
\end{figure}
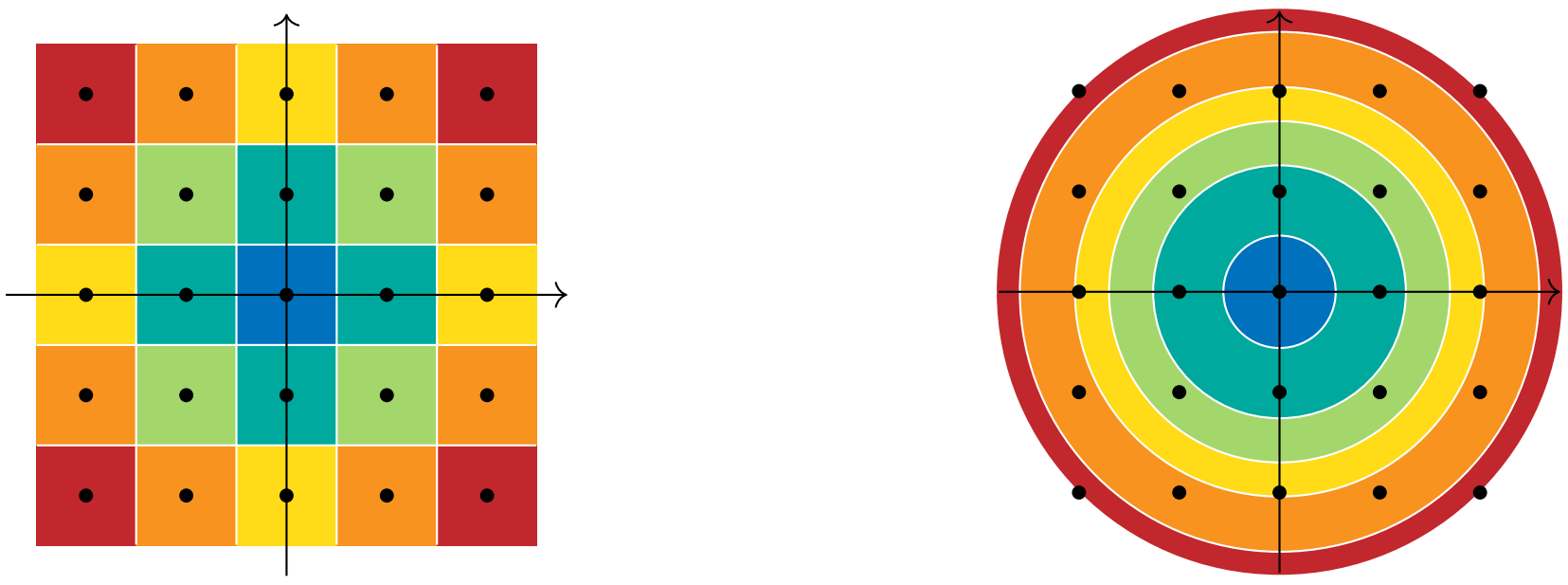

In order to derive the radial form of the Riemann sum in \autoref{eq:latt_SphericalCCSintegral} we need to count how many lattice points are located at a certain radius $r$ so that the spherical means $G^L_\delta$ and $G^L_{xx}$ are weighted such that they equal the four-dimensional sum from \autoref{eq:latt_CCSintegral}, see also \autoref{fig:RiemannSumSphericalCoordinates}.

To derive this weight function $\nu(r)$ we use the hypercubic symmetry of the problem. The hypercubic or hyperoctahedral group $H_n = S_2^n \rtimes S_n$is defined the a subgroup of $O(n)$ that leaves the faces and vertices of a hypercube invariant. Its elements can be described by matrices of the form 
\begin{align}
    A_{ij} = (-1)^{a_i} \delta_{i \sigma(j)} \quad \text{with} \quad a_i\in \Z/2\Z ~,~~ \sigma \in S_n~.
\end{align}
This follows from the invariance criterion $A e_i \overset{!}{=} \pm e_j$ for $ i,j\in\{1,..,n\}$ where $\{e_1,e_2,\ldots\}$ denotes the canonical basis of $\R^n$. We interpret the components $a_i$ as reflections along the $i$-axis and the $\sigma$ as permutation of the basis vectors. For a more detailed description see Ref. \cite{Baake1982}.

To count the number of points on a radius we first determine a formula for the length $\nu_{H_n}(x)$ of an $H_n$-orbit of a given lattice site $x$ with $x_0\geq x_1\geq\ldots x_{n-1} \geq 0$ . One obtains
\begin{align}
 \nu_{H_n}(x) = |\Gamma_x^{S_n}| |\Gamma_x^{S_2^n}|  = |\Gamma_x^{S_n}|  \prod_\mu |\Gamma_{x
 _\mu}^{S_2}|  
\end{align}
where $\Gamma_x^{S_2^n}$ denotes the orbit of the reflection subgroup of $H_n$ and  $\Gamma_x^{S_n}$ the orbit of the permutations of $x$. The orbit of a component $|\Gamma_{x_\mu}^{S_2}|$ is easily seen to have length one if $x_\mu=0$ and length two else. This yields for $x_0\geq x_1\geq\ldots x_{n-1} \geq 0$
\begin{align}
 |\Gamma_x^{S_2^n}| = \prod_{\mu} (1+\sgn(x_\mu)) 
\end{align}
with the convention  $\sgn(0) = 0 $. For the orbit length of the permutation subgroup $|\Gamma_x^{S_n}|$ we identify the stabilizer of  the point $x$ via a case-by-case analysis on points with $x_0\geq x_1\geq\ldots x_{n-1} $ and use the orbit stabilizer theorem to count the orbit elements. The result is shown in \autoref{tab:S4_OrbitsStabilizers} and can be used to derive the formula
\begin{align}
	|\Gamma_x^{S_n}| = 1-\bar{\delta}_{03} + 4(\bar{\delta}_{01} + \bar{\delta}_{23}) + 6\bar{\delta}_{12} + 2(\bar{\delta}_{01}\bar{\delta}_{12} + \bar{\delta}_{12}\bar{\delta}_{23}) + 4\bar{\delta}_{01}\bar{\delta}_{23} + 2\bar{\delta}_{01}\bar{\delta}_{12}\bar{\delta}_{23} 
\end{align}
with $\bar{\delta}_{\mu\nu}=1-\delta_{x_\mu x_\nu}$.

Finally we use that each orbit of $H_n$ has exactly one element in the positive sublattice $\Lambda_a^{n+} = \{x\in\Lambda_a^n|x_0\geq \ldots \geq x_{n-1} \geq 0\}$. This lets us recover the total weight function from \autoref{eq:latt_SphericalCCSintegral} as 
\begin{align}
	\nu(r) &= \sum_{x\in\Lambda_a^{4+} , |x|=r} |\Gamma_x^{S_2^n}| |\Gamma_x^{S_n}|~.
\end{align}

\begin{table}[H]
	\centering
	\caption{Stabilizer groups and orbit lengths of $x\in a\Z^4 $ with $a>0$ and $x_0\geq x_1 \geq x_2 \geq x_3\geq0$ under the permutation group $S_4$. }
	\label{tab:S4_OrbitsStabilizers}
	\begin{tabular}[c]{c|c|c|c}
		case & $\operatorname{Stab}_x^{S_4}$ & $|\operatorname{Stab}_x^{S_4}|$ & $|\Gamma_x^{S_4}|$ \\ \hhline{=|=|=|=}		$x_0\neq x_1 \neq x_2 \neq x_3$ & $\{\one\}$ & $1$ & $24/1 = 24$ \\ \hline
		$\begin{array}{c}
			x_0 = x_1 \neq x_2 \neq x_3 \\
			x_0 \neq x_1 = x_2 \neq x_3 \\
			x_0 \neq x_1 \neq x_2 = x_3
		\end{array}$ & $S_2$ & $2$ & $24/2 = 12$ \\ \hline
		$x_0= x_1 \neq x_2 = x_3$ & $S_2 \times S_2$ & $4$ & $24/4 = 6$ \\ \hline
		$\begin{array}{c}
			x_0 = x_1 = x_2 \neq x_3 \\
			x_0 \neq x_1 = x_2 = x_3 
		\end{array}$ & $S_3$ & $6$ & $24/6 = 4$ \\ \hline
		$x_0= x_1 = x_2 = x_3$ & $S_4$ & $24$ & $24/24 = 1$
	\end{tabular}
\end{table}

\section{Computational details for the master integrals}
\label{app:ComputationalDetails}

To compute the master integral $J^L$ from \autoref{eq:MasterJ} we use the  hyper cubic symmetry to restrict the computations of $J^L(x)$ to lattice points $x = (x_0,x_1,x_2,x_3)$ with $x_0 \geq x_1 \geq x_2 \geq x_3 \geq 0$.  To further reduce the computational effort we evaluate one dimension of the integral with residual calculus for the poles $\pm \i \omega_p$. For $x\in\Lambda^4_a$ with $x_0 > 0$ this yields
\begin{align}
	\frac{J^L(x)}{1+am} \overset{x_0> 0}{=}  \int\limits_{\B_3} \frac{\odif[order=3]{p}}{(2\pi)^3} \frac{\e^{i\vv{p}\vv{x}} \e^{-\omega_p x_0}}{2\mathcal{E}_p}  = \frac{1}{\pi^3} \int\limits_{\left[0, \frac{\pi}{a} \right]^3} \odif[order=3]{q} ~ \frac{ \e^{\i \vv{p}\vv{x}} \e^{-\omega_p x_0}}{\sqrt{\sigma(\vv{p})(4\alpha(\vv{p}) + \sigma(\vv{p}))}}
	\label{eq:latt_JinTMR}
\end{align}
with some auxiliary functions  defined as
\begin{align}
	\omega_p &\coloneq \frac{2}{a} \arsinh \left(\sqrt{\frac{a^2\sigma(\vv{p})}{4
			\alpha(\vv{p})}}\right)  ~, \qquad  \mathcal{E}_p \coloneq \frac{\alpha(\vv{p})}{a}\sinh(a\omega_p)~,\label{eq:AuxiliariesEnergy} \\
	\alpha(\vv{p}) &\coloneq 1 + am + \frac{a^2}{2}\hat{\vv{p}}^2  ~, \qquad
	\sigma(\vv{p}) \coloneq m^2 + (1+am)\hat{\vv{p}}^2 + \frac{a^2}{2} \sum_{k<l}\hat{p}_k^2\hat{p}_l^2~. \notag
\end{align}
The remaining 3-dimensional integration is done numerically using an adaptive routine from the cubature package for C++/Julia \cite{Johnson2005}, which allows for an efficient computation of the high number of integrals. As the integrand exhibits fast oscillations and exponential damping we further modify the integral to stabilize and speed up the numerical integration for $m=0$ and $x_0>20a$. We truncate the integration area to $[0,p_{\text{trunc}}]^3 \subset \left[0, \frac{\pi}{a} \right]^3 $ with 
\begin{align}
	ap_{\text{trunc}} &= 2 \arcsin\left[\sqrt{\frac{ \sinh^2\left(5\ln(10)a/x_0\right)}{1-2\sinh^2\left(5\ln(10)a/x_0\right)}} \right] \in (0,\pi) ~. \label{eq:qtrunc_massless}
\end{align}
One can show that $|a^2J^L(x) - a^2J^L_{\text{trunc}}(x)| \leq \left.\frac{ \e^{-\omega_p x_0}}{\sqrt{a^2\sigma(\vv{p})(4\alpha(\vv{p}) + a^2\sigma(\vv{p}))}}\right|_{p=0}  10^{-10} =\frac{1}{2}  10^{-10}$, so that no significant error is introduced by the truncation.

To ensure that no major errors occurred during  numerical integration, the asymptotic behavior of $J^L(x)$ for large radii is checked against the scaling of the continuum function $J(r) = \frac{m_P}{4\pi^2 r}K_1(m_P r)$, which is $r^{-2}$ at zero fermion mass and $\e^{-r m_P} r^{-3/2}$ else.

The deduced integrals $J^L_\mu(x)$, $I^L(x)$ are obtained by evaluating the finite differences as 
\begin{align}
	I^L(x) &= m J^L(x) - \frac{1}{2} \sum_\mu \left(J^L(x+a\hat{\mu}) - J^L(x) \right) + \left(J^L(x-a\hat{\mu}) - J^L(x) \right) \\
	J^L_\mu(x) &= \frac{1}{2} \left(J^L(x+a\hat{\mu}) -  J^L(x-a\hat{\mu}) \right)~. \label{eq:latt_IJmuInLatticeUnits}
\end{align}

Finally, we provide the expression for the two-point function of the local vector current in the time-momentum representation,
\begin{align}
  G_{33}(x_0) =  8 \int_{{\cal B}_3} \frac{d^3 p}{(2\pi)^3} 
\frac{e^{-2\omega_{p}x_0}({p^{^{\!\!\!\circ}}}_1^2+{p^{^{\!\!\!\circ}}}_2^2+C(\vec p)^2)}{\sigma(\vv{p}) (4\alpha(\vv{p}) + a^2 \sigma(\vv{p}))}
\label{eq:latt_TMRcorrelator}
\end{align}
with 
\begin{align}
C(\vv{p}) = \frac{1}{2} a\hat{\vv{p}}^{\,2} + m -\frac{a\sigma(\vv{p})}{2\alpha(\vv{p})}.
\end{align}

\section{Bessel functions}
\label{app:BesselIdentities}

The modified Bessel functions of second kind $K_n(x)$ are important for the above analysis and occure via the following Fourier integral \cite[][see Eq. 20-22]{Paladini1999},  
\begin{align}
	\int\limits_{\R^n} \brldif[n]{p} \frac{\e^{\i px}}{(m_P^2+p^2)^\nu} = \frac{2}{(4\pi)^{n/2}\Gamma(\nu)} \left(\frac{2m_P}{|x|}\right)^{\frac{n}{2}-\nu} K_{\frac{n}{2}-\nu}(m_P|x|) 
	\label{eq:BesselIntegral}
\end{align}
Here $K_\rho$ denotes the $\rho$-th modified Bessel function of the second kind. They obey
\begin{align}
	K_\rho (z) = K_{\rho-2}(z) + \frac{2(\rho-1)}{z}K_{\rho-1}(z) \label{eq:BesselKRecursion}
\end{align}
which can be found in \cite{Watson1922} and \cite{WolframResearch_BesselFunctions}. The derivative of $K_\rho$ is 
\begin{align}
    \pdv{}{z} K_\rho(z) = \frac{\rho}{z} K_\rho(z) -K_{\rho+1}(z)~.
\end{align}
This result can be used to derive the useful identity
\begin{align}
	\partial_\mu \frac{m^\rho}{|x|^\rho} K_\rho(m|x|)= - \frac{m^{\rho+1} x_\mu}{|x|^{\rho+1}} K_{\rho+1}(m|x|)~. \label{eq:BesselKDerivative}
\end{align}

\section{Gegenbauer methods}
\label{app:Gegenbauer}
To evaluate Fourier integrals in spherical coordinates it can be useful to use Gegenbauer polynomials and the Gegenbauer expansion of the Fourier factor. The latter is given by
\begin{align}
	\e^{\i z \cos(\varphi)} = 2 \sum_{n=0}^{\infty} (n+1) \i^n \frac{1}{z} J_{n+1}(z) C_n (\cos(\varphi)) ~,\label{eq:GegenbauerExp_FourierFactor}
\end{align}
where we identify $z\coloneq \frac{1}{a}2\pi |\nu| |x| $ and $\cos(\varphi) = \hat{\nu}\cdot \hat{x}$. The first 
Gegenbauer polynomials $C_n(x)$ read \begin{align}
	C_0(x) = 1 ~,~ C_1(x) = 2x ~,~C_2(x)=4x^2 -1 ~,~~\notag \\
    C_3(x) = -4x + 8x^3 ~,~C_4(x) = 16x^4 - 12x^2 + 1 ~ 
\end{align}
and are known to fulfill the orthogonality relation
\begin{align}
	\frac{1}{|\Omega|} \int \odif{\Omega_u} C_n(\hat{x}\cdot\hat{u}) C_m(\hat{y}\cdot\hat{u}) = \frac{1}{n+1} \delta_{nm} C_n(\hat{x}\cdot \hat{y})~. \label{eq:GegenbauerOrthogonality}
\end{align}
The above relations can be found for example in \cite{Gradshteyn:TISP:book}.

\end{document}